\documentclass[reprint,amsmath,amssymb,aps,prb,superscriptaddress,nofootinbib,onecolumn]{revtex4-2}

\usepackage{graphicx}
\usepackage{bm}
\usepackage{booktabs}
\usepackage{proof}
\usepackage{dsfont}
\usepackage[margin=1in]{geometry}
\usepackage{multirow}
\usepackage{tikz}
\usepackage{l3draw}

\newcommand{\Pf}{\operatorname{Pf}}
\newcommand{\Tr}{\operatorname{Tr}}
\newcommand{\sign}{\operatorname{sign}}
\newcommand{\Amat}{\mathcal{A}}
\newcommand{\idop}{\mathds 1}

\newcommand{\ii}{\mathrm{i}}

\usepackage[colorlinks=true, linkcolor=red, citecolor=blue]{hyperref}

\ExplSyntaxOn
\NewDocumentCommand{\Parallelogramm}{}{
    \draw_begin:
        \draw_transform_xslant:n { .6 }
        \draw_path_rectangle:nn { 0pt , 0pt } { .60em , .4em }
        \draw_path_use_clear:n { stroke }
    \draw_end:
}
\ExplSyntaxOff
\newcommand{\pnths}[1]{\left(#1\right)}                                 
\newcommand{\brkts}[1]{\left[#1\right]}                                 
\newcommand{\set}[1]{\left\{#1\right\}}                                 
\newcommand{\abs}[1]{\left|#1\right|}                                   
\newcommand{\lrangle}[1]{\left\langle#1\right\rangle}                   

\newcommand{\leftD}[1]{\overset{\leftarrow}{[d#1]}}
\newcommand{\rightD}[1]{\overset{\rightarrow}{[d#1]}}

\usetikzlibrary{arrows.meta,decorations.markings}
\definecolor{cpos}{RGB}{178,24,43}
\definecolor{cneg}{RGB}{244,165,130}
\definecolor{czero}{RGB}{150,150,150}
\definecolor{chA}{RGB}{33,102,172}
\definecolor{chB}{RGB}{103,169,207}

\tikzset{
  lab/.style    = {circle, draw, thick, minimum size=6.6mm, inner sep=0pt, font=\small},
  colA/.style   = {lab, fill=black!80, text=white},          
  colB/.style   = {lab, fill=white,    text=black},          
  colC/.style   = {lab, fill=gray,    text=white},          
  bond/.style   = {thick},
  onsite/.style = {thick, dashed},
  oddc/.style   = {line width=1.6pt, red!75!black},          
  slot/.style   = {font=\scriptsize, fill=white, inner sep=0.8pt},
  tag/.style    = {font=\small, anchor=north west, inner sep=0pt},
}

\begin{document}

\title{A Pfaffian Weight Formula for Simulations of Interacting Majorana Zero Modes}

\author{Mark Johnston}
\affiliation{Department of Physics and Center for Functional Materials, 
Wake Forest University, Winston-Salem, North Carolina 27109, USA}
\author{Emilie Huffman}
\email{ehuffman@wfu.edu}
\affiliation{Department of Physics and Center for Functional Materials, 
Wake Forest University, Winston-Salem, North Carolina 27109, USA}

\begin{abstract}
Majorana zero modes (MZMs) can emerge as the collective behavior of fermions on a lattice, and they are increasingly found to have interesting applications for quantum computing as the building blocks of robust, decoherence-resistant qubits. However, any platform dense enough to engineer a useful number of qubits, such as a vortex lattice in an iron-based superconductor, an array of nanowires, or a patterned topological-insulator surface, must host many interacting Majorana modes. The collective behavior is difficult to simulate with conventional nonperturbative quantum many-body methods such as quantum Monte Carlo (QMC), because the Majorana models have no conserved particle number, and the standard QMC weight is a square root of a determinant with an unresolved sign. This work describes a way around that obstacle. Here the weight of an interaction-expansion configuration is shown to be a single Pfaffian of a matrix whose dimension is set by the expansion order alone, and which resolves the sign of the weight. This is in contrast to the known result in quantum information called the matchgate-shadow formula for fermionic Gaussian states, which involves Pfaffians of matrices whose dimensions are the lattice size times the number of operators, which will grow to be very large as timestep $d\tau\rightarrow 0$. 
We demonstrate the use of this Pfaffian formula by applying it to QMC simulations of a new interacting \textit{Zigzag Majorana-Hubbard model} on the honeycomb lattice that is time-reversal symmetric. After introducing the model, we give an effective description of it as a Kitaev honeycomb magnet, study it numerically for interaction coupling $g>0$, and show that its phase diagram consists of an extended semimetal phase for nonzero $g$ which favors the Haldane mass channel, but any potential phase transition will be at some finite $g$ outside of our simulation window. This is in contrast to the previously studied Majorana-Hubbard model on the honeycomb lattice which breaks time-reversal and has a massive Haldane phase already at arbitrarily small $g>0$.
\end{abstract}

\maketitle

\section{Introduction}\label{sec:Intro}
Majorana zero modes (MZMs), originally introduced by \cite{Read:1999fn} and described by Kitaev \cite{AYuKitaev_2001} and Ivanov \cite{PhysRevLett.86.268}, are not fundamental particles, but rather an emergent phenomenon that arises from interacting electrons, typically as vortex core states, or more generally defect states \cite{Nayak2008,Alicea2012,DasSarma2015,Yazdani2023}. Their origin as protected modes makes them candidates for decoherence-resistant qubits \cite{Minissale2024}. Any platform that is dense enough to be useful will hold many modes at finite spacing, making the resulting system a many-body problem of interactions rather than simply a collection of free modes. Theoretical understanding of such interacting systems is thus important yet still limited.

A number of candidate platforms have been identified for realizing such MZMs. In materials, they may arise through vortices, where it is possible to form an ordered lattice with a tunable field \cite{FuKane2008}. Fu-Kane surfaces, involving a topological-insulator with induced superconductivity, are a proposed pathway and $\mathrm{Bi}_2\mathrm{Te}_3/\mathrm{Nb}\mathrm{Se}_2$, $\mathrm{Fe}(\mathrm{Te,Se})$, and $\mathrm{LiFeAs}$ are some candidate materials for this \cite{Xu2015,Sun2016,Zhang2018,Wang2018,Machida2019,Zhu2020,LiM2022,Chiu2020,MachidaHanaguri2024}. A related setting is through Kitaev magnets \cite{Kitaev_2006,JackeliKhaliullin2009}, where itinerant Majorana fermions arise as nearest neighbor hopping particles on a honeycomb lattice that are coupled to static fluxes. The commonly studied material candidate for such magnets is $\alpha$-RuCl$_3$ \cite{Kasahara2018,Takagi2019}.
Examples of engineering MZMs involve nanowires, quantum-dot Kitaev chains, and island arrays on topological insulators \cite{Lutchyn2010,Oreg2010,Karzig2017,VijayHsiehFu2015,Mourik2012,MicrosoftAzureQuantum2025,Legg2025,Dvir2023,Lutchyn2018,Flensberg2021,Minissale2024}.

Theoretical treatments of interacting MZMs on two dimensional spatial lattices have been performed through mean-field theory, renormalization group analysis, and exact diagonalization of small systems \cite{RahmaniFranz2019,ChiuPikulinFranz2015,Rahmani2015PRL,Rahmani2015PRB,Milsted2015}. For one-dimensional or quasi-one-dimensional systems, density matrix renormalization group has also been used \cite{RahmaniPikulinAffleck2019}. The effective interacting Hamiltonian models consist of a hopping term plus a four-fermi interaction. For Majorana operators, the most local such interaction for a single species involves four sites, as same-species Majorana operators sharing a site square to unity. Predictions based on this work so far include emergent supersymmetry \cite{Lee2007} in one dimension, and dimerized, symmetry-broken, and gapless phases on square, honeycomb, Kagome, and triangular lattices in two dimensions, where calculations rely on zero hopping, perturbation theory, small system sizes, or quasi-one-dimensional systems \cite{OBrienFendley2018,AffleckRahmaniPikulin2017,WamerAffleck2018,Kamiya2018,LiFranz2018,Tummuru2021,Holdhusen2026,LiLantagneFranz2019,JanssenSeifert2022,Grover2014,HsiehHalaszGrover2016,PikulinFranz2017,FidkowskiKitaev2010}.

Until our recent study of the square-lattice Majorana-Hubbard model \cite{johnston2026}, fully two-dimensional nonperturbative unbiased calculations of these single-flavor theories at finite hopping had not yet been performed. This is due to a couple of key obstacles for Quantum Monte Carlo (QMC) \cite{AffleckRahmaniPikulin2017}, which is the only known unbiased and nonperturbative technique that potentially has polynomial scaling for two-dimensional systems. The first obstacle is the sign ambiguity: QMC for fermions typically makes use of the fermion determinant and is optimized for fast determinantal updates \cite{BlankenbeclerScalapinoSugar1981,AssaadEvertz2008}, however Majorana models have fundamental weights that are Pfaffians. The magnitudes of the Pfaffian weights can be written as square roots of determinants, though this leaves a sign ambiguity \cite{LiJiangYao2015}.  Pfaffian-based formulas for the QMC weights are therefore necessary and are a newer frontier for algorithmic optimization. Han, Wan and Yao have developed a Pfaffian Monte Carlo (PfQMC) for precisely this purpose which introduces new fast update methods \cite{Han:2024egz}, and more recently an HMC variant has been introduced by Hauschild et. al. \cite{Hauschild2026}. However, calculations are typically one-dimensional due to the second obstacle for QMC: the sign problem \cite{TroyerWiese2005}. This is a separate issue that arises from negative Pfaffian weights \cite{HayataYamamoto2017,LiJiangYao2016,Wei2016,WangL2015,LiYao2019,Wei_2024,HuffmanChandrasekharan2014}, and leads to computational costs which scale exponentially in system size.

Formulas for such Majorana-related Pfaffians have been developed and explored by two other communities in addition to condensed matter \cite{ShiZhang2017,Klich_2014,Han:2024egz}: the nuclear physics community for state overlaps \cite{OnishiYoshida1966,PhysRevC.79.021302,PhysRevLett.108.042505,MIZUSAKI2018237}, and the quantum information community for matchgates \cite{Wan2022Matchgate}. These formulas result in Pfaffians of matrices whose dimensions grow with the volume of the system size times the number of time slices/operators in each weight, resulting in very large matrices. They can be modified with BSS-like formulas \cite{BlankenbeclerScalapinoSugar1981, Han:2024egz,Wimmer2012} to grow only with system volume, but then they are no longer in a stable form because they involve products of propagators over imaginary time \cite{BalianBrezin1969}. At lower temperatures this results in ill-conditioned matrices, and they need careful stabilization routines before they can be trusted. They thus cannot independently serve as a trusted reference for stable  QMC calculations in their lower dimensional form.

This work introduces and proves a closed Pfaffian form for Majorana weights which can be such a trusted reference. It is a generalized form of what we recently used to simulate the square lattice Majorana-Hubbard model in \cite{johnston2026}. It is stable and the dimension of its matrices grows with the number of operators in each weight, but without the additional system size factor that the other formulas involve. It is motivated by the Fermion Bag expansion \cite{HuffmanChandrasekharan2017,HuffmanChandrasekharan2020,Huffman:2018obn}, which computes the partition function for a Hamiltonian $H=\sum_l H_l$, which is in a form that can be written as a sum of local $H_l$ terms, as
\begin{equation}\label{eq:fermion_bag_expansion}
\begin{aligned}
    Z &= \mathrm{Tr}(e^{-\beta H}) = \sum_{k=0}^{\infty} (-1)^{k} \int_{0\le\tau_1<\cdots<\tau_k\le\beta} d\tau_1\cdots d\tau_k\;\mathrm{Tr}\big(H^{k}\big)
    \\
   & = \sum_{k}\sum_{\{l\}} (-1)^{k} \int [d\tau]\;\mathrm{Tr}\big(H_{l_1}H_{l_2}\cdots H_{l_k}\big),
\end{aligned}
\end{equation}

where $[d\tau]$ is a time-ordered measure for the $H_l$ operators and we are counting $l_i$ left to right.
Because there is no Trotterization, this is a continuous-time expansion \cite{RubtsovSavkinLichtenstein2005,Gull2011,SandvikKurkijarvi1991,HuffmanChandrasekharan2017}, and there are no discrete ``time slices'' where there is a full Hamiltonian operator with auxiliary field at each time slice, but rather there is an expansion order $k$. Our formula involves a stable Pfaffian of a matrix that grows with $k$, 
but the standard stable Pfaffian formulas from the other communities would grow as $\mathrm{Vol}\times k$, with $\mathrm{Vol}$ the system size. In this work, we also show the equivalence of the weights computed by this new formula to those of the well-known matchgate formula.

We show a concrete application of this formula by introducing a new Majorana model on the honeycomb lattice \cite{HouChamonMudry2007,Herbut2006}, and using the formula to ensure stable simulations. We call this model the \textit{Zigzag Majorana-Hubbard model} because it involves four-fermi interactions involving four sites along the zigzag directions of a honeycomb lattice. Unlike previously introduced honeycomb Majorana models with quartic ``Y'' interactions \cite{LiFranz2018}, this one is even under time-reversal symmetry transformations. Like other Majorana honeycomb models, this model also has an interpretation as a Kitaev magnet within a fixed flux sector. We discuss the Kitaev magnet  \cite{Takahashi2021,YatsutaMross2024,SongYouBalents2016,Kaul2015} interpretations of the new model, and then give our simulations at positive interaction coupling for systems of up to 288 sites. The simulations show an enhancement of the Haldane mass order parameter \cite{Haldane1988} over an extended semimetal region (resulting in two-component Dirac fermions in the continuum), though we are not able to locate a phase-transition out of the semimetal phase in the sign-mild region. 

The paper is organized as follows: In Section \ref{sec:Formula and Proof} we give the full formula and proof, as well as some examples of applicable models. In Section \ref{sec:Matchgate} we then show its equivalence to the already known matchgate-motivated formulas. In Section \ref{sec:Applications} we give details of how to apply the formula to particular models and simulations. Section \ref{sec:Simulation} then gives our results for the Zigzag Majorana-Hubbard model, and then Section \ref{sec:Discussion} contains our Discussion and Conclusions.

\section{Formula and Proof}\label{sec:Formula and Proof}

\subsection{Formula}\label{subsec:Formula}
Suppose that in Eq. \eqref{eq:fermion_bag_expansion} it is possible to rewrite the Hamiltonian (up to a constant) in terms of local pieces $H_{l_\tau} = \rho(\idop - \ii\alpha_\tau\gamma_{i_{\tau,1}}\gamma_{j_{\tau,1}})(\idop - \ii\alpha_\tau\gamma_{i_{\tau,2}}\gamma_{j_{\tau,2}})$, where $\rho$ is a Hamiltonian-specific constant factor, $\ii$ is the imaginary unit, and each $\gamma$ is a Majorana operator.
The discrete $\tau=1,2,\ldots,k$ are labels for continuous imaginary times, so each $\tau$ corresponds to a unique real value on the interval $[0,\beta]$, with $\beta$ the inverse temperature. Additionally, $i_\tau$ and $j_\tau$ are labels for the Majorana operators specific to the index $\tau$, including information such as site index, Majorana species, and/or spin.
With $H_{l_\tau}$ in this form, it is possible to express Eq. \eqref{eq:fermion_bag_expansion} as
\begin{equation}\label{eq:partitionfunction}
    Z = \sum_{k,\set{l}}\lambda^k\int[d\tau]\Tr\brkts{\prod_{\tau=1}^k(\idop - \ii\alpha_\tau\gamma_{i_\tau}\gamma_{j_{\tau}})},
\end{equation}
where the constant $\lambda$ is related to any constant factors like $\rho$ which are contributed by each $H_{l_\tau}$ during the expansion. Here, $\set l = \set{\big.(i_1,j_1), (i_2, j_2),\ldots,(i_k,j_k)}$ is a \textit{configuration} specifying the labels $i_\tau,j_\tau$ for each $\tau\in[k]$ (with the notation $[k]=\set{1,2,\ldots,k}$ for integer $k>0$). We are summing over all $\set l$, that is, over all configurations. Without loss of generality, we take $\alpha_\tau\neq 0$ and $i_\tau\neq j_\tau$, which we justify in Appendix C. The convention for the time ordering of non-commutative products in this paper is that smaller values of the product index (e.g. $\tau$) appear to the left of larger values, unless stated otherwise, e.g. $\prod_i X_i = X_1X_2\cdots X_n$.

Examples of models where $H$ can be decomposed into local terms taking the form of products of binomials, and hence for which continuous-time simulation using our formula is well-suited, include
\begin{align}
    (\text{$O(4)$ symmetric model \cite{PhysRevLett.128.117202}}) 
    &&\!\!\!
    H &= -\sum_{\left\langle i, j\right\rangle} \exp \Big(\kappa_{ij} \sum_{\alpha=\uparrow, \downarrow} (c^\dagger_{i\alpha} c_{j\alpha} + c^\dagger_{j\alpha} c_{i\alpha})\Big) .
    \label{eq:spincharge}
    \\
    (\text{$t$-$V$ model  \!\cite{ScalapinoSugar1985}}) 
    &&\!\!\!
    H &= \sum_{\lrangle{ij}}\!\brkts{-t_{ij}\pnths{c_i^\dagger c_j+c_j^\dagger c_i} + V\pnths{n_i-\frac12}\pnths{n_j-\frac12}} + \mu\sum_{i}n_i
    \label{eq:tV_ham}.
    \\
    (\text{Majorana-Hubbard model \cite{johnston2026}}) 
    &&\!\!\!
    H &= \ii t\sum_{\left\langle ij\right\rangle}\eta_{ij}\gamma_i \gamma_j +g\sum_{\text{plaquettes}}\gamma_i\gamma_j\gamma_l\gamma_m. 
    \label{eq:MH_ham}
\end{align}
We note that while our application example is for the Fermion Bag expansion, this formula is also useful as a trusted stable reference for standard auxiliary-field calculations \cite{PhysRevB.105.085151}. 

Before introducing the formula, we give a brief overview of Majorana operators, as they are key to understanding many of the ideas throughout this paper. Given a complex fermionic mode (labelled $j$) with annihilation and creation operators $c_j,c_j^\dagger$, we define the two Majorana operators $\gamma_{j,1},\gamma_{j,2}$ to be the ``real'' and ``imaginary'' parts of $c_j$ (up to normalization):
\begin{equation*}
    c_j = \frac{\gamma_{j,1}+\ii\gamma_{j,2}}{2},\qquad c_j^\dagger = \frac{\gamma_{j,1}-\ii\gamma_{j,2}}{2}.
\end{equation*}
Inverting these equations gives $\gamma_{j,1} = c_j + c_j^\dagger$ and $\gamma_{j,2} = -\ii(c_j - c_j^\dagger),$
revealing both Majorana operators to be Hermitian. Take two generic Majorana labels $\ell$ and $\ell'$ of the form $\ell = (j,\varsigma)$ with $j$ the fermionic mode (listing site index, spin, flavor, etc.) and $\varsigma$ the Majorana species index. The anticommutation relations satisfied by $c_j$ and $c_j^\dagger$ imply that Majorana operators have the anticommutation relation $\set{\gamma_\ell,\gamma_{\ell'}} = 2\delta_{\ell\ell'}$, which in turn implies $\gamma_\ell^2 = \idop$ for all labels $\ell$. 

The polynomially-scaling, sign-ambiguity-free, and stable evaluation of the traces of Majorana binomials within the time-ordered integral of Eq. \eqref{eq:partitionfunction} represents one of the largest challenges to performing QMC for interacting Majorana models. \textit{We show that these traces may be calculated in polynomial time as}
\begin{equation}\label{eq:theformula}
    \Tr\brkts{\prod_{\tau=1}^k(\idop-\ii\alpha_\tau\gamma_{i_\tau}\gamma_{j_{\tau}})} = \Tr(\idop)\Pf(\Amat) = \Tr(\idop)\Pf\begin{bmatrix}
        \mathcal D & -\mathcal B_{2,1}^T & \cdots & -\mathcal B_{k,1}^T \\
        \mathcal B_{2,1} & \mathcal D & \cdots & -\mathcal B_{k,2}^T \\
        \vdots & \vdots & \ddots & \vdots \\
        \mathcal B_{k,1} & \mathcal B_{k,2} & \cdots & \mathcal D \\
    \end{bmatrix},
\end{equation}
where $\Amat$ is a complex $2k\times2k$ anti-symmetric matrix with $2\times2$ blocks $\mathcal D$ along the diagonal and $\mathcal B_{\tau',\tau}$ (defined for $1\leq\tau<\tau'\leq k$) on the off-diagonals, given by\footnote{We cannot combine square roots in expressions like Eq \eqref{eq:D_and_B_matrices}, since $\sqrt{\alpha_\tau\alpha_{\tau'}} \neq \sqrt{\alpha_\tau}\sqrt{\alpha_{\tau'}}$ for $\alpha_\tau$ in general.}
\begin{equation}\label{eq:D_and_B_matrices}
    \mathcal D = \begin{pmatrix}
        0 & 1 \\ -1 & 0
    \end{pmatrix},
    \qquad
    \mathcal B_{\tau',\tau} =  \ii\sqrt{\alpha_{\tau'}}\sqrt{\alpha_{\tau}} \begin{pmatrix}
        \delta_{i_{\tau'},i_\tau} & \delta_{i_{\tau'},j_\tau} \\ \delta_{j_{\tau'},i_\tau} & \delta_{j_{\tau'},j_\tau}
    \end{pmatrix}.
\end{equation}

Eq. \eqref{eq:theformula} shows that the trace may be written as the Pfaffian of a matrix whose dimension scales with the expansion order $k$, meaning that the calculation of the trace scales as $\mathcal O(k^3)$, suitable for more economical stable calculations in continuous time. We have successfully employed it for the first nonperturbative study of the Majorana-Hubbard model at finite hopping on lattices of up to 400 sites \cite{johnston2026}, and in Section \ref{sec:Simulation} we demonstrate a nonperturbative study of a \textit{Zigzag Majorana-Hubbard model} on a Honeycomb lattice which utilizes this Pfaffian formula. The remainder of this section will be dedicated to proving Eq. \eqref{eq:theformula}.



\subsection{Proof}\label{subsec:Proof}
\noindent
Expanding the trace on the left-hand side of Eq. \eqref{eq:theformula} gives \textit{expansion terms} of the form
\begin{equation}\label{eq:expansion_term}
    (-\ii)^n \times \alpha_{\tau_1}\cdots\alpha_{\tau_n} \times \Tr\pnths{\gamma_{i_{\tau_1}}\gamma_{j_{\tau_1}}\cdots\gamma_{i_{\tau_n}}\gamma_{j_{\tau_n}}},
\end{equation}
for $0\leq n \leq k$, with the trivial $n=0$ case corresponding to $\Tr(\idop)$. This notation implies $\tau_{q} < \tau_{q'}$ if $q<q'$.

Let $n_{\ell}$ be the \textit{multiplicity} of the label $\ell$, which is the number of times the factor $\gamma_{\ell}$ appears in the product of operators inside the expansion term Eq. \eqref{eq:expansion_term}. If any Majorana operator has an odd multiplicity, this forces the trace to vanish, a fact proven in Appendix Section \ref{appendix:Proof of Traces of Majorana Products}. Hence, every \textit{non-vanishing} expansion term must have $n_\ell$ even for all labels $\ell$. It is thus easy to see that all non-trivial expansion terms must have $n\geq 2$.

By ignoring the constant factors in front of the trace in Eq. \eqref{eq:expansion_term}, grouping every Majorana operator according to its label yields
\begin{equation}\label{eq:rearrangement_sign}
    \Tr\pnths{\prod_{q=1}^n \gamma_{i_{\tau_q}}\gamma_{j_{\tau_q}}} =  \mathcal S\Tr\pnths{\prod_{\ell}\gamma_{\ell}^{n_\ell}}
\end{equation}
where $\mathcal S=\pm 1$ is the permutation sign acquired after grouping the operators. In general this sign depends on the ordering of labels chosen for the product. Note that if all $n_\ell$ are even then the traces do not vanish, and the right-hand-side reduces to $\mathcal S\Tr(\idop)$ which is nonzero, allowing us to identify $\mathcal S$ with
\begin{equation}\label{eq:permutation_sign}
    \mathcal S = \frac{\Tr\pnths{\displaystyle\prod_{q=1}^n\gamma_{i_{\tau_q}}\gamma_{j_{\tau_q}}}}{\Tr(\idop)},
\end{equation}
which gives the correct signs for Eq. \eqref{eq:rearrangement_sign}, and then also gives zero when at least one $n_\ell$ is odd and the traces on both sides of Eq. \eqref{eq:rearrangement_sign} vanish. 

To work with relations involving Pfaffians or determinants, Grassmann integration is a very useful tool. For a review of how Grassmann algebras work, including properties of Grassmann generators\footnote{Other sources may refer to Grassmann ``variables'' here. We use the term ``generator'' as it appropriately demonstrates the role these objects have as the fundamental building block of the Grassmann algebra. By calling them ``variables'', it can give the impression that they are ``stand-ins'' for some other objects, when that is not the case. This also distinguishes the generators from ``elements'' of the Grassmann algebra, which are objects built from the generators themselves.} and the rules and properties of Grassmann integration, see Appendix Section \ref{Appendix:Grassmann Review}. We define a correspondence between Majorana operators and Grassmann generators according to $\gamma_{\ell_{\tau}} \leftrightarrow \xi_{\ell,\tau}$, with the time slice in the Majorana label included as a secondary index in the generator label. The sign $\mathcal S$ of Eq. \eqref{eq:permutation_sign} is relevant to these anticommuting Grassmann generators as well, where if all $n_\ell$ are even,
\begin{equation}\label{eq:Grassmann_relation}
    \prod_{q=1}^n \xi_{i_{\tau_q},\tau_q} \xi_{j_{\tau_q},\tau_q} =  \mathcal S\prod_\ell\prod_{\tau\in \ell}\xi_{\ell,\tau} =  \mathcal S\prod_\ell\xi_{\ell,\tau_1^{(\ell)}}\cdots \xi_{\ell,\tau_{n_\ell}^{(\ell)}},
\end{equation}
with the notation $\tau\in\ell$ denoting those $\tau$ for which $\ell_\tau = \ell$. Since each label $\ell$ will generally be associated with different subsets of time slices in $[k]$, we use $\tau_q^{(\ell)}$ to denote the $q$-th time slice in which the label $\ell$ appears, for $q\in[n_\ell]$. The value of $\mathcal S$ will always match between the Grassmann and Majorana products, as the strict time-ordering of the product ensures we never need to move one instance of $\gamma_\ell$ or $\xi_{\ell,\tau}$ past another $\gamma_\ell$ or $\xi_{\ell,\tau'}$, as this is the only type of transposition where the permutation sign would differ between Majorana operators (which commute with themselves) and the corresponding Grassmann generators (which anticommute for $\tau\neq\tau'$). The result \eqref{eq:Grassmann_relation} will be important at a later stage. For now, consider the following Grassmann integral, defined for a fixed label $\ell$ with multiplicity $n_\ell$:
\begin{equation}\label{eq:I_ell_integral_integral}
    \mathcal I_\ell^{(n_\ell)} = \int\leftD{\xi}_\ell \exp\pnths{-\ii\sum_{(\tau<\tau')\in \ell}\sqrt{\alpha_{\tau'}}\sqrt{\alpha_\tau}\xi_{\ell,\tau'}\xi_{\ell,\tau}},\quad\text{with}\quad \leftD{\xi}_\ell = \prod_{\tau\in \ell}d\xi_{\ell,\tau} = d\xi_{\ell,\tau_{1}^{(\ell)}}\cdots d\xi_{\ell,\tau_{n_\ell}^{(\ell)}}.
\end{equation}
The left arrow on the measure tells us that the differential $d\xi_{\ell,\tau_1^{(\ell)}}$ appears furthest to the left in the measure, with larger $\tau_q^{(\ell)}$ appearing sequentially to its right. 
We prove in Appendix Section \ref{Appendix:Inductive Proof} the value of a generalized version of this integral: 
\begin{equation*}
    \int\leftD{\xi}_\ell \exp\pnths{\sum_{(\tau<\tau')\in \ell}z_{\tau}z_{\tau'}\xi_{\ell,\tau'}\xi_{\ell,\tau}} = \begin{cases}
        \,\displaystyle\prod_{\tau\in\ell}z_{\tau}, &\text{$n_\ell$ even},
        \\
        0, &\text{$n_\ell$ odd}.
    \end{cases}
\end{equation*}
Our integral is the special case of this with $z_\tau = e^{-\ii\pi/4}\sqrt{\alpha_{\tau}}$:
\begin{equation}\label{eq:I_ell_integral_value}
    \mathcal I_\ell^{(n_\ell)} = \begin{cases}
        (-\ii)^{n_\ell/2} \displaystyle\prod_{\tau\in\ell}\sqrt{\alpha_{\tau}}, &\text{$n_\ell$ even},
        \\
        0, &\text{$n_\ell$ odd}.
    \end{cases}
\end{equation}
Next, consider the product of these integrals over all labels $\mathcal I = \prod_{\ell}\mathcal I_\ell^{(n_\ell)}$, which by Eq. \eqref{eq:I_ell_integral_integral} is
\begin{equation}\label{eq:integral_insertion}
    \mathcal I = \int\pnths{\prod_{\ell}\leftD{\xi}_{\ell}}
    \exp\brkts{-\ii\sum_\ell\sum_{(\tau<\tau')\in \ell}\sqrt{\alpha_{\tau'}}\sqrt{\alpha_\tau}\xi_{\ell,\tau'}\xi_{\ell,\tau}}.
\end{equation}
If any $n_\ell$ is odd, then $\mathcal I = 0$. From here on, assume that every $n_\ell$ is even, so $\mathcal I \neq 0$. Using Eq. \eqref{eq:I_ell_integral_value},
\begin{equation}\label{eq:value_of_I}
    \mathcal I = \prod_{\ell}\pnths{(-\ii)^{n_\ell/2}\prod_{\tau\in\ell}\sqrt{\alpha_{\tau}}\;}
    =(-\ii)^{n} \times \alpha_{\tau_1} \cdots \alpha_{\tau_{n}},
\end{equation}
where we have used the fact that every time slice $\tau$ is associated with the two distinct labels $i_\tau$ and $j_\tau$ and a constant $\alpha_\tau$, implying both $\sum_\ell n_\ell = 2n$, and that for each $q\in[n]$ exactly two factors of $\sqrt{\alpha_{\tau_q}}$ enter the product --- one for each label associated with time slice $\tau$.

Observe that the relation \eqref{eq:Grassmann_relation} holds even if we replace every Grassmann generator by its corresponding differential:
\begin{equation*}
    \prod_{q=1}^n d\xi_{i_{\tau_q},\tau_q} d\xi_{j_{\tau_q},\tau_q} = \mathcal S\prod_\ell\prod_{\tau\in \ell}d\xi_{\ell,\tau} =  \mathcal S\prod_\ell\leftD{\xi}_\ell.
\end{equation*}
We can therefore multiply both sides of Eq. \eqref{eq:integral_insertion} by $\mathcal S$ to obtain
\begin{equation}\label{eq:SI1}
    \mathcal{SI} = \int\prod_{q=1}^n d\xi_{i_{\tau_q},\tau_q} d\xi_{j_{\tau_q},\tau_q}
    \exp\brkts{-\ii\sum_\ell\sum_{(\tau<\tau')\in \ell}\sqrt{\alpha_{\tau'}}\sqrt{\alpha_\tau}\xi_{\ell,\tau'}\xi_{\ell,\tau}}.
\end{equation}
But by the definition of $\mathcal S$ in Eq. \eqref{eq:permutation_sign} and the result \eqref{eq:value_of_I}, we also have that
\begin{equation}\label{eq:SI2}
    \mathcal S\mathcal I= \frac{(-\ii)^{n}\alpha_{\tau_1}\cdots\alpha_{\tau_{n}}\Tr\pnths{\displaystyle\prod_{q=1}^n\gamma_{i_{\tau_q}}\gamma_{j_{\tau_q}}}}{\Tr(\idop)}.
\end{equation}
The numerator of $\mathcal SI$ is precisely the expansion term as it is written in Eq. \eqref{eq:expansion_term}, and so in equating the right-hand sides of Eqs. \eqref{eq:SI1} and \eqref{eq:SI2}, we conclude that expansion terms of the form \eqref{eq:expansion_term} can be calculated as the following Grassmann integral:
\begin{equation*}
    (-\ii)^{n} \alpha_{\tau_1}\cdots\alpha_{\tau_{n}}\Tr\pnths{\displaystyle\prod_{q=1}^n\gamma_{i_{\tau_q}}\gamma_{j_{\tau_q}}}
    = \Tr(\idop)\int\prod_{q=1}^n d\xi_{i_{\tau_q},\tau_q} d\xi_{j_{\tau_q},\tau_q}
    \exp\brkts{-\ii\sum_\ell\sum_{(\tau<\tau')\in \ell}\sqrt{\alpha_{\tau'}}\sqrt{\alpha_\tau}\xi_{\ell,\tau'}\xi_{\ell,\tau}}.
\end{equation*}
This expression gives us only one expansion term, but we can put all expansion terms into a single Grassmann integral by introducing Grassmann binomial terms. To see how this works, consider the largest possible expansion term of the form \eqref{eq:expansion_term}, where $n=k$ and every Majorana bilinear operator that can be included in the expansion term is included (and suppose in this case that the term does not vanish), given by
\begin{equation}
    (-\ii)^{k} \alpha_{1}\cdots\alpha_{k}\Tr\pnths{\displaystyle\prod_{\tau=1}^{k}\gamma_{i_{\tau}}\gamma_{j_{\tau}}}
    =\Tr(\idop)\int\leftD{\xi^2}
    \exp\brkts{-\ii\sum_\ell\sum_{(\tau<\tau')\in \ell}\sqrt{\alpha_{\tau'}}\sqrt{\alpha_\tau}\xi_{\ell,\tau'}\xi_{\ell,\tau}},
    \label{all}
\end{equation}
where this integral has the ``full'' differential
\begin{equation*}
    \leftD{\xi^2} = \prod_{\tau=1}^{k} d\xi_{i_\tau,\tau}d\xi_{j_\tau,\tau}.
\end{equation*}
This integral in Eq. (\ref{all}) can be reduced to any of the other expansion terms in the following way: suppose that we choose $\idop$ for the Majorana binomial operator at $\tau$ in the left-hand-side of Eq. \eqref{eq:theformula}. Multiplying the integrand in Eq. (\ref{all}) by $-\xi_{i_\tau,\tau}\xi_{j_\tau,\tau}$, prevents any terms containing factors of $\xi_{i_\tau,\tau}$ or $\xi_{j_\tau,\tau}$ in the exponential from contributing nontrivially to the integral. Such terms become multiplicative identities and the result is to eliminate the factor $-\ii\alpha_\tau$ from the integral. We can thus get all contributions from the binomial expansion of the left-hand-side of Eq. \eqref{eq:theformula} by including a Grassmann \textit{binomial} $(1-\xi_{i_\tau,\tau}\xi_{j_\tau,\tau})$ in Eq. (\ref{all}) for every $\tau$. The $\xi_{i_\tau,\tau}\xi_{j_\tau,\tau}$ takes care of the $\idop$ in the binomial operator at that $\tau$, and the unit is for the terms that include the quadratic Majorana contribution:
\begin{equation*}
    \Tr\brkts{\prod_{\tau=1}^{k}\pnths{\idop-\ii\alpha_{\tau}\gamma_{i_\tau}\gamma_{j_\tau}}} = \Tr(\idop)\int\leftD{\xi^2}
    \underset{\text{inserted binomials}}{\underbrace{\prod_{\tau=1}^{k}(1-\xi_{i_\tau,\tau}\xi_{j_\tau,\tau})}}\exp\brkts{-\ii\sum_\ell\sum_{(\tau<\tau')\in \ell}\sqrt{\alpha_{\tau'}}\sqrt{\alpha_\tau}\xi_{\ell,\tau'}\xi_{\ell,\tau}}.
\end{equation*}
We can write the inserted binomials as Grassmann exponentials, allowing us to express the trace as the Grassmann integral of a single exponential\footnote{The combination of exponentials is justified in Grassmann property (e) listed in Appendix Section \ref{Appendix:Grassmann Review} Subsection 1.}:
\begin{equation}\label{eq:almost_trace}
    \Tr\brkts{\prod_{\tau=1}^{k}\pnths{\idop-\ii\alpha_{\tau}\gamma_{i_\tau}\gamma_{j_\tau}}} = \Tr(\idop)\int\leftD{\xi^2}
    \exp\brkts{-\sum_{\tau=1}^{k}\xi_{i_\tau,\tau}\xi_{j_\tau,\tau} -\ii\sum_\ell\sum_{(\tau<\tau')\in \ell}\sqrt{\alpha_{\tau'}}\sqrt{\alpha_\tau}\xi_{\ell,\tau'}\xi_{\ell,\tau}}.
\end{equation}
By defining the Grassmann vector $\xi = \begin{pmatrix}\xi_{i_1,1} & \xi_{j_1,1} & \cdots \xi_{i_k,k} & \xi_{j_k,k}\end{pmatrix}^T$ we can rewrite the exponent on the right-hand side of \eqref{eq:almost_trace} as the following matrix product (for more details, see Appendix Section \ref{Appendix:Matrix Product}):
\begin{equation}\label{eq:matrix_product}
    -\sum_{\tau=1}^{k}\xi_{i_\tau,\tau}\xi_{j_\tau,\tau} -\ii\sum_\ell\sum_{(\tau<\tau')\in \ell}\sqrt{\alpha_{\tau'}}\sqrt{\alpha_\tau}\xi_{\ell,\tau'}\xi_{\ell,\tau} = -\frac12\xi^T\Amat\xi,
\end{equation}
where the matrix $\Amat$ is given by Eq. \eqref{eq:theformula}. By inserting Eq. \eqref{eq:matrix_product} into Eq. \eqref{eq:almost_trace}, we obtain
\begin{equation*}
    \Tr\brkts{\prod_{\tau=1}^k(\idop-\ii\alpha_\tau\gamma_{i_\tau}\gamma_{j_{\tau}})} = \Tr(\idop)\int\leftD{\xi^2}
    \exp\brkts{-\frac12\xi^T\Amat\xi} = \Tr(\idop)\Pf(\Amat),
\end{equation*}
where in the final equality we use Eq. \eqref{eq:Pfaffian} to write the Grassmann integral as the Pfaffian of $\Amat$, which concludes the proof of Eq. \eqref{eq:theformula}.

\section{Relation to Matchgate Trace Formula}\label{sec:Matchgate}
In this section we relate our Pfaffian matrix identity (\ref{eq:theformula}) to others developed in quantum information and nuclear physics contexts. All are aimed at the problem of computing the trace of a product of exponentials of fermionic bilinear operators, or their limits such as projectors (for state overlaps) or binomial factors including a constant and a bilinear. These formulas all involve Pfaffians in order to remove the sign ambiguity, which occurs in problems without particle number conservation, where determinants can return only the square of the trace \cite{Klich_2014,PhysRevC.79.021302}. In the first context, a Pfaffian formula was developed by Robledo in order to compute state overlaps for nuclear structure and remove the \textit{Onishi sign ambiguity} \cite{PhysRevC.79.021302,PhysRevLett.108.042505,MIZUSAKI2018237}. Next, the quantum information community encountered these trace expressions in a matchgate simulability \cite{10.1098/rspa.2008.0189,bravyi2004lagrangianrepresentationfermioniclinear} context and developed a matchgate-shadow identity generalized in \cite{Wan2022Matchgate}. Finally, auxiliary field QMC identified a sign-ambiguity in many-body fermion simulations, and resolved it with Pfaffian formulas in \cite{Han:2024egz,Wei_2024,Klich_2014}. In these three contexts, the stable versions of these formulas developed all have dimensions set by the number of fermion modes (internal degrees of freedom times lattice sites, or number of qubits in the system) times the number of time slices/operators. This is different from the formula introduced by this paper, which has its dimension set by the number of time slices/operators alone. Here we show the equivalence of this formula to that of the quantum information matchgate expression given by Wan et al. in \cite{Wan2022Matchgate}.

We assume a $2^n$-dimensional Hilbert space so that the Majorana basis has $2n$ operators $\gamma_{\ell}$, with $\ell\in[2n]$. Let $X$ be some operator acting on this Hilbert space. Then $X$ can be expressed in the Majorana basis as
\begin{equation}\label{eq:Maj_basis_rep}
    X = c_0\idop + \sum_{s=1}^{2n}\sum_{1\leq \mu_1<\cdots<\mu_s\leq 2n} c_{\mu_1\cdots\mu_s}\gamma_{\mu_1}\cdots\gamma_{\mu_s},
\end{equation}
with $c_{\mu_1\cdots\mu_s}$ a totally anti-symmetric tensor of rank $s$. Wan et al. define the \textit{Grassmann representation} of $X$ in the following way: let $\theta = (\theta_1 \; \cdots \; \theta_{2n})^T$ be some vector of $2n$ Grassmann generators. Then the Grassmann representation of $X$ in terms of $\theta$ is given by Eq. \eqref{eq:Maj_basis_rep} with $\gamma_{\mu_i}\mapsto\theta_{\mu_i}$ and $\idop \mapsto 1$:
\begin{equation}\label{eq:Grassmann_rep}
    \omega(X;\theta) = c_0 + \sum_{s=1}^{2n}\sum_{1\leq \mu_1<\cdots<\mu_s\leq 2n} c_{\mu_1\cdots\mu_s}\theta_{\mu_1}\cdots\theta_{\mu_s}.
\end{equation}
The matchgate formula derived in \cite{Wan2022Matchgate} allows the computation of traces of arbitrary products of operators in the Majorana basis as:
\begin{equation}\label{eq:OG_matchgate}
    \Tr\pnths{\prod_{\tau=1}^m{X^{(\tau)}}} \!= \Tr(\idop)(-1)^{nm(m-1)/2}\!\!\int\! \leftD\theta\pnths{\prod_{\tau=1}^m\omega\pnths{X^{(\tau)};\theta^{(\tau)}}}\!\exp\pnths{\sum_{1\leq i < j \leq m}\!\! (-1)^{i+j+1}{\theta^{(i)}}^T\theta^{(j)}}.
\end{equation}
Here $m$ is an even number, and $X^{(\tau)}$ is any operator written in the Majorana basis with $2n$ distinct operators. Further, $\theta^{(\tau)} = (\theta^{(\tau)}_1 \; \cdots \; \theta^{(\tau)}_{2n})^T$ is a vector of $2n$ Grassmann generators, with each time slice $\tau\in[m]$ getting its own vector, i.e. its own ``copy'' of the Grassmann generators $\theta_1,\ldots,\theta_{2n}$. Finally, the measure is given by \begin{equation*}
    \leftD\theta = \leftD{\theta^{(1)}}\cdots \leftD{\theta^{(m)}}, \quad \text{where }\quad \leftD{\theta^{(i)}} = d\theta^{(i)}_{1}\cdots d\theta^{(i)}_{2n}.
\end{equation*}
(We have reversed the direction of the measure in Eq. \eqref{eq:OG_matchgate} relative to the formula as presented in \cite{Wan2022Matchgate} to keep the notation consistent with the previous Section \ref{subsec:Proof}. The sign is unchanged because the measure contains $2mn$ differentials with $m$ even).
What we refer to as the ``matchgate formula for the Pfaffian weight'' is a special case of Eq. \eqref{eq:OG_matchgate} with $k$ instances of $X^{(\tau)} = (\idop-\ii\alpha_\tau\gamma_{\ell_{\tau,1}}\gamma_{\ell_{\tau,2}})$ in the trace, where we are using a unified label notation with $i_\tau = \ell_{\tau,1}$ and $j_\tau = \ell_{\tau,2}$. Since the matchgate formula requires $m$ to be an even integer, we set $m=k$ if $k$ is even, and otherwise take $m=k+1$ with $X^{(m)} = \idop$ as padding. Then Eq. \eqref{eq:OG_matchgate} becomes
\begin{equation}
    \Tr\pnths{\prod_{\tau=1}^mX^{(\tau)}} = \Tr(\idop)(-1)^{nm(m-1)/2}\int \leftD{\theta}\exp\pnths{\ii\sum_{\tau=1}^k\alpha_\tau \theta^{(\tau)}_{\ell_{\tau,1}}\theta^{(\tau)}_{\ell_{\tau,2}} + \sum_{1\leq i < j \leq m} (-1)^{i+j}{\theta^{(i)}}^T\theta^{(j)}},
\end{equation}
\begin{figure}[t]
    \centering

\usetikzlibrary{decorations.pathreplacing,backgrounds,fit}

\newcommand{\one}{\mathbf{1}}
\newif\ifshowlinks
\showlinkstrue          

\def\twon{6}                                  
\def\m{6}                                     
\def\slices{1/1/2, 2/2/3, 3/1/4, 4/5/6, 5/3/4} 
\def\dx{0.95}                                 
\def\dy{0.78}                                 

\tikzset{
  inact/.style  = {circle, fill=black!25, inner sep=0pt, minimum size=4.2pt},
  act/.style    = {circle, draw=black, thick, fill=black!80, text=white,
                   inner sep=0pt, minimum size=5.4mm, font=\scriptsize},
  pairlink/.style  = {line width=2.2pt, blue!45!black, opacity=0.55},
  labellink/.style = {thick, red!70!black},
  hdr/.style    = {font=\small},
}

\resizebox{\textwidth}{!}
{\begin{tikzpicture}[x=\dx cm, y=-\dy cm]   

  \fill[black!6] (0.45,\m-0.42) rectangle (\twon+0.55,\m+0.42);
  \draw[dashed, black!55] (0.45,\m-0.42) rectangle (\twon+0.55,\m+0.42);

  \foreach \t in {1,...,\m} {
    \foreach \u in {1,...,\twon} {
      \node[inact] (c-\t-\u) at (\u,\t) {};
    }
  }

  \foreach \t/\i/\j in \slices {
    \node[act] (a-\t-\i) at (\i,\t) {$i$};
    \node[act] (a-\t-\j) at (\j,\t) {$j$};
  }

  \ifshowlinks
  \begin{scope}[on background layer]
    \foreach \t/\i/\j in \slices { \draw[pairlink] (\i,\t) -- (\j,\t); }
  \end{scope}
  \draw[labellink] (a-1-1) to[bend right=35] (a-3-1);   
  \draw[labellink] (a-1-2) -- (a-2-2);                  
  \draw[labellink] (a-2-3) to[bend left=30]  (a-5-3);   
  \draw[labellink] (a-3-4) to[bend left=30]  (a-5-4);   
  \fi

  \node[hdr, anchor=east] at (0.3,-0.05) {$\tau\,\backslash\,\mu$};
  \foreach \u in {1,...,\twon} \node[hdr] at (\u,-0.05) {$\u$};
  \foreach \t in {1,...,\m} \node[hdr, anchor=east] at (0.25,\t) {$\t$};

  \foreach \t/\i/\j in \slices {
    \node[font=\footnotesize, anchor=west] at (\twon+0.75,\t)
      {$X^{(\t)}=\idop-\mathrm{i}\alpha_{\t}\gamma_{\i}\gamma_{\j}$};
  }
  \node[font=\footnotesize, anchor=west] at (\twon+0.75,\m)
    {$X^{(\m)}=\idop$ \ (padding)};

  \draw[decorate, decoration={brace, amplitude=5pt, mirror}]
    (0.55,\m+0.6) -- (\twon+0.45,\m+0.6)
    node[midway, below=6pt, font=\footnotesize] {$2n=6$ Majorana labels};
  \draw[decorate, decoration={brace, amplitude=5pt}]
    (-0.55,\m+0.35) -- (-0.55,0.65)
    node[midway, left=6pt, font=\footnotesize, align=right] {$m=5+1$ copies\\(time slices)};

  \begin{scope}[shift={(\twon+4.45, 1.62)}]
    \tikzset{legtxt/.style={font=\footnotesize, anchor=west, align=left}}
    \node[act] (L1m) at (0,0) {$i$};
    \node[legtxt] (L1t) at (0.35,0)
      {active generator\\ $\eta_{(\tau,a)}=\theta^{(\tau)}_{\ell_{\tau,a}}$};
    \node[inact] (L2m) at (0,1.25) {};
    \node[legtxt] (L2t) at (0.35,1.25)
      {inactive generator\\ $\theta^{(\tau)}_{\mu}$ with $\mu\notin\{i_\tau,j_\tau\}$};
    \ifshowlinks
    \draw[pairlink] (-0.3,2.5) -- (0.3,2.5);
    \node[legtxt] (L3t) at (0.35,2.5)
      {identity pairings in $\Amat$ ($\mathcal{D}$ block):\\ the two active generators at time $\tau$};
    \draw[labellink] (-0.3,3.75) -- (0.3,3.75);
    \node[legtxt] (L4t) at (0.35,3.75)
      {label pairings in $\Amat$ ($\mathcal{B}$ block):\\ active generators in the same column};
    \node[draw=black!55, rounded corners=2pt, inner sep=5pt,
          fit={(L1m)(L1t)(L4t)(-0.3,3.75)}] {};
    \else
    \node[draw=black!55, rounded corners=2pt, inner sep=5pt,
          fit={(L1m)(L1t)(L2t)}] {};
    \fi
  \end{scope}

\end{tikzpicture}}

    \caption{Each row of this $m\times 2n$ grid represents a time slice, and each column represents a unique Majorana label, with $k=5$ and $n=3$. Every site in the grid represents a generator appearing within the measure $\leftD{\theta}$. The active generators in row $\tau$ correspond to the two Majorana operators appearing in the binomial $X^{(\tau)}$, and are drawn as large dark nodes. The inactive generators corresponding to valid Majorana operators not present in the binomial $X^{(\tau)}$ are represented here by small light nodes. The ``padding'' operator $X^{(m)} = \idop$ is shown as a shaded region in row $m=k+1$, containing no active generators. Generators sharing time slice $\tau$ (connected by blue lines) correspond to entries along the block-diagonals $\mathcal D$ within $\Amat$, and generators at time slices $\tau<\tau'$ sharing a label $\ell$ (connected by red lines) represent nonzero entries in $\mathcal B_{\tau',\tau}$. The role of the selector matrix $P$ is to effectively prune this grid by removing inactive generators and leaving only the $2k$ active generators.}
    \label{fig:m x 2n generator grid}
\end{figure}
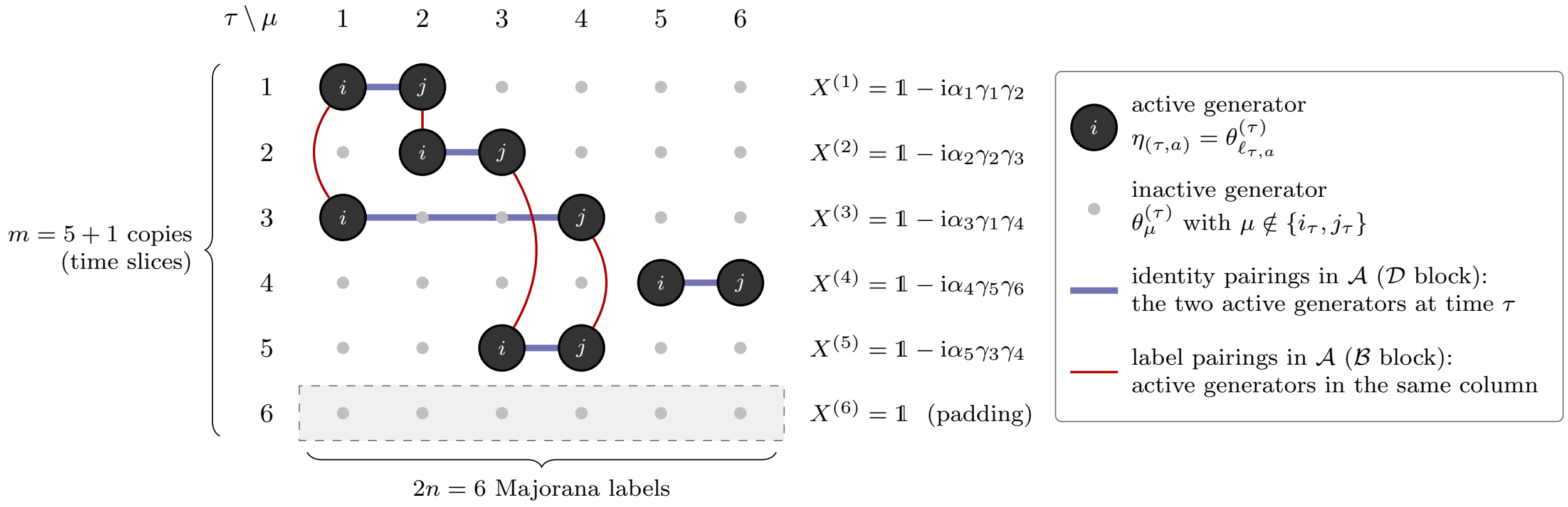
\\
where each Grassmann binomial $\omega\left(X^{(i)};\theta^{(i)}\right)$ has been included as an exponential as we did in Eq. \eqref{eq:almost_trace}, and we have then rescaled every generator, $\theta\to\ii\theta$. This flips the sign
of each quadratic term in the exponent and, by Eq. \eqref{eq:linearCoV}, has unit Jacobian
$\ii^{2nm}=1$ because $m$ is even.
We take another step of connecting to Eq. (\ref{eq:theformula}) by defining the compound Grassmann vector $\theta = \left({\theta^{(1)}}^T \; \cdots \; {\theta^{(m)}}^T\right)^T$, and then defining a $2k\times 2nm$ ``selector matrix'' $P$ with entries $P_{(\tau,a),(i,\mu)} = \delta_{\tau,i}\delta_{\mu,\ell_{\tau,a}}$ whose role is to pick out the two ``active generators'' out of the $2n$ total generators for a given time slice $\tau$ (Fig. \ref{fig:m x 2n generator grid}). Therefore $(P\theta)_{(\tau,a)} = \theta^{(\tau)}_{\ell_{\tau,a}}$, and we can write the summations in the exponent as matrix products:
\begin{equation}\label{eq:theformula(matchgate)}
\begin{aligned}
    \frac{1}{\Tr(\idop)}\Tr\pnths{\prod_{\tau=1}^mX^{(\tau)}} \!=\! (-1)^{nm(m-1)/2}&\!\!\int  \leftD{\theta}\exp\pnths{\!-\frac12(P\theta)^T\Lambda(P\theta)\! -\! \frac12\theta^TS\theta} \!= \Pf(S)\Pf(P^T\!\Lambda P + \!S),\; \\
    \text{with}\quad S &= M\otimes I_{2n}, \qquad
    \Lambda = -\ii\bigoplus_{\tau=1}^k(\alpha_\tau\mathcal D),
\end{aligned}
\end{equation}
where $I_{2n}$ is the $2n\times 2n$ identity matrix and $M$ is an $m\times m$ matrix given by $M_{ij} = \sign(i-j)(-1)^{i+j}$, so the matrix $S$ has components $S_{(i,\mu),(j,\nu)} = M_{ij}\delta_{\mu\nu}$. In the last equality we have used the Grassmann Pfaffian identity Eq. \eqref{eq:Pfaffian}, along with the fact that $\Pf(S) = (-1)^{nm(m-1)/2}$ which can be easily shown by taking $X^{(\tau)} = \idop$ for all $\tau$, making $\Lambda=O_{2k}$ with $O_{2k}$ the $2k\times 2k$ zero matrix.

So far we have written the ``matchgate'' Pfaffian formula into a known matrix operation form, and it scales as $\mathcal O(n^3k^3)$. We can use this formulation to show that Eq. \eqref{eq:theformula(matchgate)} is equal to the $\mathcal O(k^3)$-scaling Eq. \eqref{eq:theformula}. We sketch the steps of the proof below, along with relevant identities or notes on each step:
\begin{center}
    \begin{tabular}{cl}
    \hline
    \multirow[t]{8}{10 cm}{$\begin{aligned}
        \\[3.8cm]\frac1{\Tr(\idop)} \Tr\pnths{\prod_{\tau=1}^mX^{(\tau)}} &= \Pf(S)\Pf(P^T\Lambda P + S),
        \\[0.05cm]
        &= (-1)^k\Pf(\Lambda)\Pf(\Lambda^{-1} + PS^{-1}P^T),
        \\[0.35cm]
        &= (-1)^k\Pf(B(\Lambda^{-1} + PS^{-1}P^T)B),
        \\[0.35cm]
        &= (-1)^k\Pf(-\Amat ),
        \\[0.35cm]
        &= \Pf(\Amat ).
    \end{aligned}$} & 
    \\ & Eq. \eqref{eq:theformula(matchgate)}
    \\ & 
    \\ & Eq. \eqref{eq:Pfaffian_inversion} 
    \\ & 
    \\ & Define $\Pf(\Lambda) = \det(B)$; then Eq \eqref{eq:congruence-transform}
    \\ & 
    \\ & See proof in Appendix Section \ref{appendix:Connection Proof}
    \\ & 
    \\ & Eq. A.72 of \cite{CARACCIOLO2013474}
    \\[0.3cm]
    \hline
\end{tabular}
\end{center}

For the full proofs of the identities involved, refer to Appendix Section \ref{appendix:Connection Proof}. This is an alternative derivation for our formula, showing that our proposed new Pfaffian weight formula gives the same values as the original formula.

\section{Using our Formula in QMC Simulations}\label{sec:Applications}
In this section, we present identities and application details useful for incorporating Eq. (\ref{eq:theformula}) into efficient Pfaffian-based QMC simulations. Our new formula straightforwardly applies to the weights in Fermion Bag QMC \cite{HuffmanChandrasekharan2020,HuffmanChandrasekharan2017,Huffman:2018obn} calculations of Majorana fermions \cite{johnston2026}, and also offers a stable reference formula for auxiliary-field Pfaffian-based QMC calculations \cite{PhysRevB.105.085151}.

\subsection{Sampling and Fast Updates}
As discussed up to this point, the weights are Pfaffians given by Eq. (\ref{eq:theformula}), which grow in dimension with the number of operator insertions. The key for efficient fermionic QMC is developing fast update formulas. For two matrices $\mathcal A'$ and $\mathcal A$, where $\mathcal A'$ has one new operator inserted at time $\tau'$ relative to $\mathcal A$, we have the relation
\begin{equation}
\mathcal A' = \begin{pmatrix} \mathcal B_{\rm new} & -\mathcal E^{T} \\ \mathcal E & \mathcal A  \end{pmatrix},
\qquad
\frac{\mathrm{Pf}\,\mathcal A'}{\mathrm{Pf}\,\mathcal A} = \mathrm{Pf}\!\left(\mathcal B_{\rm new} + \mathcal E^{T} \mathcal A^{-1} \mathcal E\right),
\qquad
\mathcal E_{(\tau,b),(\tau',a)} = \ii\,\sigma_{\tau,\tau'}\sqrt{\alpha_{\tau'}}\sqrt{\alpha_\tau}\;\delta_{\ell_{\tau,b},\ell_{\tau',a}},
\end{equation}
where $\sigma_{\tau,\tau'}=+ 1$ or $\sigma_{\tau,\tau'}=- 1$ depending on whether time indices $\tau$ are greater than or less than the index $\tau'$ of the new operator, respectively. Because these Pfaffians are of antisymmetric matrices, we can write
\begin{equation}
\left|\mathrm{Pf}\!\left(\mathcal B_{\rm new} + \mathcal E^T \mathcal A^{-1} \mathcal E\right)\right| = \sqrt{\left|\frac{\det \mathcal A'}{\det \mathcal A}\right|}.
\end{equation}
Thus, up to a sign ambiguity, we can use the already established determinant-based algorithms (and Fermion Bag routines described in \cite{johnston2026}) to sample $\sqrt{\det \mathcal A}$ rather than $\mathrm{Pf}(\mathcal A)$, and then take care of the sign of the Pfaffian by shifting it to the observable:
\begin{equation}
\langle O\rangle = \frac{\langle s\,O_b\rangle_{|W|}}{\langle s\rangle_{|W|}},
\qquad
s(b) = \mathrm{sgn}\,W(b).
\end{equation}
Section \ref{subsec:Correlation Functions} gives details on computing the observables. For our simulations in Section \ref{sec:Simulation}, we sample using the BSS form for determinant weight updates, and then use our stable Pfaffian formula to compute the sign in the measurement phase. We also use our stable formula as a trusted reference to test the stabilization of our updates, since stabilization is an issue for BSS.

\subsection{Chemical Potential Terms}

When a chemical potential term is added to a complex fermion model, its weights can be computed stably as Pfaffians using our formula, and such Pfaffian weights no longer factor the way they do at half-filling. Here we show how this works for the $t$-$V$-$\mu$ model in Eq. \eqref{eq:tV_ham}. This model has traces of the following form:
\begin{equation}\label{eq:tVmu expansion}
    W_{tV\mu} = \Tr\brkts{\prod_{s=1}^{\mathrm{Vol}} \pnths{\idop -\ii(-1)^s\tanh\pnths{\frac{\beta\mu}2}\gamma_{s,1}\gamma_{s,2}}
    \prod_{\tau=1}^k \pnths{\idop - \frac{\ii V}{2t}\gamma_{i_\tau,1}\gamma_{j_\tau,2}}\pnths{\idop - \frac{\ii V}{2t}\gamma_{i_\tau,2}\gamma_{j_\tau,1}}},
\end{equation}
where $\mathrm{Vol}$ is the number of sites in the lattice, and $i_\tau,j_\tau\in[\mathrm{Vol}]$ are understood as site indices in this context. To re-write these traces for use in the Pfaffian weight formula \eqref{eq:theformula}, we can define new constants and labels. For a new index $\tau'\in[\mathrm{Vol} + 2k]$, let the new constants be
\begin{equation*}
    \alpha_{\tau'} = \begin{cases}
        (-1)^{\tau'}\tanh\pnths{\frac{\beta\mu}2}, & 1 \leq {\tau'} \leq \mathrm{Vol},
        \\
        V/2t & \mathrm{Vol} < {\tau'} \leq \mathrm{Vol}\!+\!2k,
    \end{cases}
\end{equation*}
and let the new labels be
\begin{equation*}
    \ell_{\tau',1} = \begin{cases}
        (\tau',1), & 1\leq \tau' \leq \mathrm{Vol},
        \\
        (i_{(\tau'-\mathrm{Vol}+1)/2},1),  & \mathrm{Vol} < \tau' \leq \mathrm{Vol}+2k, \quad \text{$\tau'-\mathrm{Vol}$ odd},
        \\
        (i_{(\tau'-\mathrm{Vol})/2},2),  & \mathrm{Vol} < \tau' \leq \mathrm{Vol}+2k, \quad \text{$\tau'-\mathrm{Vol}$ even},
    \end{cases}
\end{equation*}
\begin{equation*}
    \ell_{\tau',2} = \begin{cases}
        (\tau',2), & 1\leq \tau' \leq \mathrm{Vol},
        \\
        (j_{(\tau'-\mathrm{Vol}+1)/2},2),  & \mathrm{Vol} < \tau' \leq \mathrm{Vol}+2k, \quad \text{$\tau'-\mathrm{Vol}$ odd},
        \\
        (j_{(\tau'-\mathrm{Vol})/2},1),  & \mathrm{Vol} < \tau' \leq \mathrm{Vol}+2k, \quad \text{$\tau'-\mathrm{Vol}$ even},
    \end{cases}
\end{equation*}
These allow us to re-write Eq. \eqref{eq:tVmu expansion} in a form suitable for calculation by Eq. \eqref{eq:theformula}:
\begin{equation}\label{eq:trace_tVmu}
    W_{tV\mu} = \Tr\brkts{\prod_{\tau'=1}^{\mathrm{Vol}+2k}\pnths{\idop -\ii\alpha_{\tau'}\gamma_{\ell_{\tau',1}}\gamma_{\ell_{\tau',2}}}} = \Tr(\idop)\Pf(\mathcal A_{tV\mu}).
\end{equation}
The dual nature of the index $\tau'$ indicates the following structure for $\mathcal A_\mathrm{tV\mu}$:
\begin{equation}
    \Amat_{tV\mu} = \begin{bmatrix}
        \mathcal C & -\mathcal M^T \\ 
        \mathcal M & \Amat_{tV}
    \end{bmatrix}.
\end{equation}
Let $\tau'_r$ denote the block-row and $\tau'_c$ denote the block-column. Here, $\mathcal C$ corresponds to $\tau'_r,\tau'_c\in\set{1,\ldots,\mathrm{Vol}}$. Since each operator only appears once for each $\tau'\leq\mathrm{Vol}$, the only non-zero entries belong to the identity blocks, so $\mathcal C = \bigoplus_{\tau'=1}^\mathrm{Vol}\mathcal D$. The block $\Amat_{tV}$ corresponds to $\tau'_r,\tau'_c \in\set{\mathrm{Vol}+1,\ldots,\mathrm{Vol}+2k}$ and is labeled as such since for a given configuration, the Pfaffian of $\Amat_{tV}$ is the weight of the configuration under the ordinary $t$-$V$ model. Finally, the off-diagonal $4k\times2\mathrm{Vol}$ block $\mathcal M$ describes cross-bonding between chemical potential operators and ordinary $t$-$V$ model operators.
Since $\mathcal C$ is invertible with inverse $\mathcal C^{-1} = -\mathcal C$, we can use Eq. \eqref{eq:decomp_1} to write
\begin{equation}\label{eq:tVmu-reduction}
    W_{tV\mu} = \Tr(\idop)\Pf(\mathcal C)\Pf(\mathcal A_{tV} + \mathcal M\mathcal C^{-1}\mathcal M^T) = \Tr(\idop)\Pf(\mathcal A_{tV} - \mathcal M\mathcal C\mathcal M^T),
\end{equation}
using $\Pf(\mathcal C) = \Pf(\bigoplus_{\tau'=1}^\mathrm{Vol}\mathcal D) = 1$ (Eq. \eqref{eq:Pf((+)D)}). While the computational scaling for Eq. \eqref{eq:tVmu-reduction} is still $\mathcal O(k^3)$, it is faster to compute for large system sizes at small $k$. 

\subsection{Transformation to real-valued matrices for computational gain}

In this section we demonstrate that for a certain class of models, the Pfaffian matrices can be written entirely in terms of real entries. We make use of this transformation to real-entries in our simulations in Section \ref{sec:Simulation}.

A configuration is said to be \textit{bipartite} if each pair of labels $\set{i_\tau,j_\tau}$ can be \textit{two-colored}, i.e. there exists some two-coloring function $c\pnths{\ell}=\pm 1$ such that $c(i_\tau) + c(j_\tau) = 0$. We prove in Appendix Section \ref{Appendix:Bipartite Proof} that the following equality holds for bipartite configurations with real coefficients $\alpha_\tau$:
\begin{equation}\label{eq:Pf(A_R)}
    \Pf(\Amat) = \pnths{\prod_{\tau=1}^k\sign(\alpha_\tau)}\Pf(\Amat_R),
\end{equation}
where $\Amat_R$ has the same form as $\Amat$ in Eq. \eqref{eq:theformula}, with the $\tau$-th block along the diagonal now given by $\sign(\alpha_\tau)\mathcal D$, and the off-diagonals are now
\begin{equation}\label{eq:real_B_offdiagonal}
    (\mathcal B_R)_{\tau',\tau} = \sqrt{|\alpha_{\tau'}\alpha_\tau|}\begin{pmatrix}
    c(i_{\tau'})
    \delta_{i_{\tau'},i_{\tau}} &
    c(i_{\tau'})
    \delta_{i_{\tau'},j_{\tau}} \\
    c(j_{\tau'})
    \delta_{j_{\tau'},i_{\tau}} & 
    c(j_{\tau'})
    \delta_{j_{\tau'},j_{\tau}}
    \end{pmatrix},\qquad (\tau<\tau').
\end{equation}
Since $\sign(\alpha_\tau)\mathcal D$ and $(\mathcal B_R)_{\tau',\tau}$ are both entirely real, $\Amat_R$ itself is a real matrix with an exactly known form. We can further simplify $\Amat_R$ by ``color-orienting'' the configuration to always place the +1-colored label on the left operator of each binomial, accomplished by the following re-mapping:
\begin{equation}
    (\idop - \ii\alpha_\tau\gamma_{i_\tau}\gamma_{j_\tau}) \to (\idop - \ii\tilde \alpha_\tau\gamma_{I_\tau}\gamma_{J_\tau}), \quad\text{where}\quad \begin{cases}
        I_\tau = i_\tau, \;\;J_\tau = j_\tau, \;\;\tilde\alpha_\tau = \alpha_\tau, & \text{if }c(i_\tau) = 1,
        \\
        I_\tau = j_\tau, \;\;J_\tau = i_\tau, \;\;\tilde\alpha_\tau = -\alpha_\tau, & \text{if }c(i_\tau) = -1.
    \end{cases}
\end{equation}
This guarantees that $c(I_\tau) = 1$ and $c(J_\tau) = -1$, so the sets $\set{I_\tau}$ and $\set{J_\tau}$ are disjoint, and $I_\tau \neq J_{\tau'}$ for any $\tau,\tau'$. For color-oriented configurations, then, the blocks $(\mathcal B_R)_{\tau',\tau}$ are diagonal with definite sign:
\begin{equation}
    (\mathcal B_R)_{\tau',\tau} = \sqrt{|\alpha_{\tau'}\alpha_\tau|}\begin{pmatrix}
        \delta_{I_{\tau'},I_\tau} & 0 \\ 0 & -\delta_{J_{\tau'},J_\tau}
    \end{pmatrix},
    \qquad (\tau<\tau').
\end{equation}
Therefore, when the configuration is color-oriented, Eq. \eqref{eq:Pf(A_R)} becomes
\begin{equation}\label{eq:Pf(A_R)_oriented}
    \Pf(\Amat) = \pnths{\prod_{\tau=1}^k\sign(\tilde\alpha_\tau)}\Pf\begin{bmatrix}
        \sign(\tilde\alpha_1)\mathcal D & -(\mathcal B_R)_{2,1} & \cdots & -(\mathcal B_R)_{k,1} 
        \\
        (\mathcal B_R)_{2,1} & \sign(\tilde\alpha_2)\mathcal D & \cdots & -(\mathcal B_R)_{k,2} 
        \\
        \vdots & \vdots & \ddots & \vdots
        \\
        (\mathcal B_R)_{k,1} & (\mathcal B_R)_{k,2} & \cdots & \sign(\tilde\alpha_k)\mathcal D 
    \end{bmatrix}.
\end{equation}
As discussed in Appendix Section \ref{Appendix:Bipartite Proof}, one limitation is that $\alpha_\tau$ must be a real number. Otherwise, complex $\alpha_\tau$ in general implies the non-existence of $\mathcal A_R$ except in a few rare cases. In those cases, the sign prefactor of Eq. \eqref{eq:Pf(A_R)_oriented} becomes a phase prefactor.


\subsection{Correlation Functions}\label{subsec:Correlation Functions}
Observables are reducible to correlation functions of the Majorana operators, which can be found with Green's functions and Wick's theorem, similar to determinantal QMC. The basic expression we need is
\begin{equation}
\left\langle X\right\rangle_C = \frac{\mathrm{Tr}\pnths{\displaystyle X \prod_{\tau=1}^k(1-\ii\alpha_{\tau}\gamma_{i_\tau}\gamma_{j_\tau})}}{\mathrm{Tr}\pnths{\displaystyle\prod_{\tau=1}^k(1-\ii\alpha_{\tau}\gamma_{i_\tau}\gamma_{j_\tau})}},
\end{equation}
where $X$ is a product of Majorana operators and $C$ refers to the particular configuration. The two-point (Green's) function is then
\begin{equation}
G_{xy} =\left\langle \gamma_x\gamma_y\right\rangle_C,\qquad G_{xx} = 1,\qquad G_{xy} = -G_{yx}, \quad (x\neq y).
\end{equation}
We can get a formula for the Green's function by using
\begin{equation}
\frac{\mathrm{Tr}\!\left[(-\ii \gamma_x\gamma_y)\cdots\right]}{\mathrm{Tr}(\idop)} = \mathrm{Pf}\pnths{\Amat^{[xy]}},
\quad
\Amat^{[xy]} = \begin{bmatrix} 0 & - \mathcal E^{T} \\ \mathcal E & \Amat \end{bmatrix},
\quad
\mathcal E = \begin{bmatrix} \uparrow & \uparrow \\ \mathcal E_x & \mathcal E_y \\ \downarrow & \downarrow \end{bmatrix},
\quad
(\mathcal E_x)_{(\tau,b)} = \ii\,\sqrt{\alpha_\tau}\;\delta_{\ell_{\tau,b},x},
\label{enlarged}
\end{equation}
where we have expanded $\Amat$ by two rows and two columns using our formula, so the Green's function is
\begin{equation}
G_{xy} \equiv \langle\gamma_x\gamma_y\rangle_C = \ii\,\frac{\mathrm{Pf}\pnths{\Amat^{[xy]}}}{\mathrm{Pf}\pnths{\Amat}} = \ii\, \mathcal E_x^{T} \Amat^{-1} \mathcal E_y \quad (x\neq y),
\qquad
G_{xx} = 1.
\end{equation}
We can therefore record all possible Green's function observables to build out general correlation functions by recording these $(\mathrm{Vol})^2$  Green's function elements, where $\mathrm{Vol}$ is the number of lattice sites. 

The enlarged matrix of Eq.~(\ref{enlarged}) can be kept real for bipartite lattice models with real $\alpha_\tau$ even for same-sublattice correlation functions. An insertion $(-\ii\gamma_x\gamma_y)$ with
$x\in A$ and $y\in B$ is color-oriented like any bond, so $\Amat^{[xy]}$ takes the real form of
Eq.~\eqref{eq:Pf(A_R)_oriented}, and
$-\ii G_{xy} = \Pf(\Amat_R^{[xy]})/\Pf(\Amat_R)$. For $x,y$ on the same sublattice a single
insertion is not color-oriented, but we can instead write
\begin{equation}
\gamma_x\gamma_y = (-\ii\gamma_x\gamma_r)(-\ii\gamma_y\gamma_r),
\end{equation}
with $r$ any site of the other sublattice (for $x,y\in B$, $(-\ii\gamma_r\gamma_x)(-\ii\gamma_r\gamma_y)$
with $r\in A$). Both insertions are then color-oriented, so
$G_{xy} = \Pf(\Amat_R^{[xr][yr]})/\Pf(\Amat_R)$, with the matrix enlarged by four rows and columns instead of two.
We use these real Pfaffians to check observables in our reference routines.

All higher order correlation functions may be computed with a Pfaffian-based Wick's theorem,
\begin{equation}
\left\langle \gamma_{x_1}...\gamma_{x_{2n}}  \right\rangle_C = \mathrm{Pf}\pnths{\Big.[G_{x_a x_b}]_{a<b}},\qquad \left\langle \gamma_a \gamma_b \gamma_c \gamma_d\right\rangle_C = G_{ab} G_{cd} -G_{ac} G_{bd} + G_{ad} G_{bc},
\end{equation}
where the second expression gives a four-point correlation example. For bipartite configurations with real $\alpha_\tau$, $G_{xy}$ is real for $x,y$ on the same sublattice and imaginary otherwise. making these products real when bond correlators are both between same sublattice site bonds or both between opposite sublattice site bonds.



\section{Simulation Example}\label{sec:Simulation}
We now give an example of applying this stable Pfaffian formula to study a variant of the Majorana-Hubbard model on the honeycomb lattice that we are calling the \textit{Zigzag Majorana-Hubbard model}. We used the Pfaffian formula to confirm that our calculations were stable as well as compute observables, and used it in conjunction with an efficient Fermion Bag algorithm.

Since this model is defined on the honeycomb lattice, we put our vector conventions here for reference in the following sections. We use Bravais vectors $\mathbf a_1=(1,0)$ and $\mathbf a_2=(\tfrac12,\tfrac{\sqrt3}{2})$, with reciprocal
vectors defined by $\mathbf a_i\cdot\mathbf b_j=2\pi\delta_{ij}$. The $L\times L$ unit cells are labelled by
$\mathbf R=n_1\mathbf a_1+n_2\mathbf a_2$. Each cell has an $A$ site at $\mathbf R$, whose three nearest
neighbors are the $B$ sites at $\mathbf R+\boldsymbol\delta_j$,
\begin{equation}
\boldsymbol\delta_1=\tfrac13(\mathbf a_1+\mathbf a_2),\qquad
\boldsymbol\delta_2=\boldsymbol\delta_1-\mathbf a_1,\qquad
\boldsymbol\delta_3=\boldsymbol\delta_1-\mathbf a_2 .
\end{equation}
We write $\gamma_{A,\mathbf R}\equiv\gamma_{\mathbf R}$ and
$\gamma_{B,\mathbf R}\equiv\gamma_{\mathbf R+\boldsymbol\delta_1}$, so that
$\gamma_{\mathbf R+\boldsymbol\delta_2}=\gamma_{B,\mathbf R-\mathbf a_1}$ and
$\gamma_{\mathbf R+\boldsymbol\delta_3}=\gamma_{B,\mathbf R-\mathbf a_2}$ (Fig.~\ref{fig:honeyZ}). We also define the $\mathbf{e}_j$ vectors, another way to find $B$-sublattice neighbors relative to $A$-sublattice sites:
\begin{equation}
\mathbf{e}_1 = 0, \qquad\mathbf{e}_2 = -\mathbf{a}_1,\qquad \mathbf{e}_3 = -\mathbf{a}_2 .
\end{equation}

\subsection{The Zigzag Majorana-Hubbard Model and its Relation to a Kitaev Honeycomb Model}

\begin{figure}\centering
\begin{tikzpicture}[scale=1.0]
\draw[thick] (-2.338,3.600) -- (-2.338,2.700);
\draw[thick] (-0.779,3.600) -- (-0.779,2.700);
\draw[thick] (0.780,3.600) -- (0.780,2.700);
\draw[thick] (2.338,3.600) -- (2.338,2.700);
\draw[thick] (3.897,3.600) -- (3.897,2.700);
\draw[thick] (-1.559,2.250) -- (-1.559,1.350);
\draw[thick] (-1.559,2.250) -- (-2.338,2.700);
\draw[thick] (-1.559,2.250) -- (-0.779,2.700);
\draw[thick] (0.000,2.250) -- (0.000,1.350);
\draw[thick] (0.000,2.250) -- (-0.779,2.700);
\draw[thick] (0.000,2.250) -- (0.780,2.700);
\draw[thick] (1.559,2.250) -- (1.559,1.350);
\draw[thick] (1.559,2.250) -- (0.780,2.700);
\draw[thick] (1.559,2.250) -- (2.338,2.700);
\draw[thick] (3.118,2.250) -- (3.118,1.350);
\draw[thick] (3.118,2.250) -- (2.338,2.700);
\draw[thick] (3.118,2.250) -- (3.897,2.700);
\draw[thick] (4.677,2.250) -- (4.677,1.350);
\draw[thick] (4.677,2.250) -- (3.897,2.700);
\draw[thick] (-0.779,0.900) -- (-0.779,0.000);
\draw[thick] (-0.779,0.900) -- (-1.559,1.350);
\draw[thick] (-0.779,0.900) -- (0.000,1.350);
\draw[thick] (0.780,0.900) -- (0.780,0.000);
\draw[thick] (0.780,0.900) -- (0.000,1.350);
\draw[thick] (0.780,0.900) -- (1.559,1.350);
\draw[thick] (2.338,0.900) -- (2.338,0.000);
\draw[thick] (2.338,0.900) -- (1.559,1.350);
\draw[thick] (2.338,0.900) -- (3.118,1.350);
\draw[thick] (3.897,0.900) -- (3.897,0.000);
\draw[thick] (3.897,0.900) -- (3.118,1.350);
\draw[thick] (3.897,0.900) -- (4.677,1.350);
\draw[thick] (5.456,0.900) -- (5.456,0.000);
\draw[thick] (5.456,0.900) -- (4.677,1.350);
\draw[thick] (0.000,-0.450) -- (0.000,-1.350);
\draw[thick] (0.000,-0.450) -- (-0.779,0.000);
\draw[thick] (0.000,-0.450) -- (0.780,0.000);
\draw[thick] (1.559,-0.450) -- (1.559,-1.350);
\draw[thick] (1.559,-0.450) -- (0.780,0.000);
\draw[thick] (1.559,-0.450) -- (2.338,0.000);
\draw[thick] (3.118,-0.450) -- (3.118,-1.350);
\draw[thick] (3.118,-0.450) -- (2.338,0.000);
\draw[thick] (3.118,-0.450) -- (3.897,0.000);
\draw[thick] (4.677,-0.450) -- (4.677,-1.350);
\draw[thick] (4.677,-0.450) -- (3.897,0.000);
\draw[thick] (4.677,-0.450) -- (5.456,0.000);
\draw[thick] (6.235,-0.450) -- (6.235,-1.350);
\draw[thick] (6.235,-0.450) -- (5.456,0.000);
\fill[blue!12] (1.559,2.250) -- (1.559,1.350) -- (2.338,0.000) -- (2.338,0.900) -- cycle;
\draw[line width=3pt,blue!50] (1.559,2.250) -- (1.559,1.350);
\draw[line width=3pt,blue!50] (1.559,1.350) -- (2.338,0.900);
\draw[line width=3pt,blue!50] (2.338,0.900) -- (2.338,0.000);
\node[font=\scriptsize,above=2pt] at (1.559,2.250) {$a_0$};
\node[font=\scriptsize,right=2pt] at (2.338,0.900) {$a_2$};
\node[font=\scriptsize,below=2pt] at (2.338,0.000) {$b_3$};
\fill[blue!6] (0.779,0.900) -- (1.559,1.350) -- (3.118,1.350) -- (2.338,0.900) -- cycle;
\draw[line width=3pt,blue!25] (0.779,0.900) -- (1.559,1.350);
\draw[line width=3pt,blue!25] (1.559,1.350) -- (2.338,0.900);
\draw[line width=3pt,blue!25] (2.338,0.900) -- (3.118,1.350);
\fill[black] (-2.338,3.600) circle (2.0pt);
\fill[black] (-1.559,2.250) circle (2.0pt);
\fill[black] (-0.779,0.900) circle (2.0pt);
\fill[black] (0.000,-0.450) circle (2.0pt);
\fill[black] (-0.779,3.600) circle (2.0pt);
\fill[black] (0.000,2.250) circle (2.0pt);
\fill[black] (0.780,0.900) circle (2.0pt);
\fill[black] (1.559,-0.450) circle (2.0pt);
\fill[black] (0.780,3.600) circle (2.0pt);
\fill[black] (1.559,2.250) circle (2.0pt);
\fill[black] (2.338,0.900) circle (2.0pt);
\fill[black] (3.118,-0.450) circle (2.0pt);
\fill[black] (2.338,3.600) circle (2.0pt);
\fill[black] (3.118,2.250) circle (2.0pt);
\fill[black] (3.897,0.900) circle (2.0pt);
\fill[black] (4.677,-0.450) circle (2.0pt);
\fill[black] (3.897,3.600) circle (2.0pt);
\fill[black] (4.677,2.250) circle (2.0pt);
\fill[black] (5.456,0.900) circle (2.0pt);
\fill[black] (6.235,-0.450) circle (2.0pt);
\draw[thick,fill=white] (-2.338,2.700) circle (2.0pt);
\draw[thick,fill=white] (-1.559,1.350) circle (2.0pt);
\draw[thick,fill=white] (-0.779,0.000) circle (2.0pt);
\draw[thick,fill=white] (0.000,-1.350) circle (2.0pt);
\draw[thick,fill=white] (-0.779,2.700) circle (2.0pt);
\draw[thick,fill=white] (0.000,1.350) circle (2.0pt);
\draw[thick,fill=white] (0.780,0.000) circle (2.0pt);
\draw[thick,fill=white] (1.559,-1.350) circle (2.0pt);
\draw[thick,fill=white] (0.780,2.700) circle (2.0pt);
\draw[thick,fill=white] (1.559,1.350) circle (2.0pt);
\draw[thick,fill=white] (2.338,0.000) circle (2.0pt);
\draw[thick,fill=white] (3.118,-1.350) circle (2.0pt);
\draw[thick,fill=white] (2.338,2.700) circle (2.0pt);
\draw[thick,fill=white] (3.118,1.350) circle (2.0pt);
\draw[thick,fill=white] (3.897,0.000) circle (2.0pt);
\draw[thick,fill=white] (4.677,-1.350) circle (2.0pt);
\draw[thick,fill=white] (3.897,2.700) circle (2.0pt);
\draw[thick,fill=white] (4.677,1.350) circle (2.0pt);
\draw[thick,fill=white] (5.456,0.000) circle (2.0pt);
\draw[thick,fill=white] (6.235,-1.350) circle (2.0pt);
\draw[thick,densely dashed,green!50!black] (1.559,2.250) -- (2.338,0.900);
\draw[thick,densely dashed,green!50!black] (1.559,1.350) -- (2.338,0.000);
\draw[thick,dotted,orange!90!black] (1.559,2.250) -- (2.338,0.000);
\node[font=\scriptsize,left=2pt] at (1.559,1.350) {$b_1$};
\end{tikzpicture}
\caption{Honeycomb lattice with parallelogram (zigzag) interactions. A cluster is a four-site segment $a_0$--$b_1$--$a_2$--$b_3$ of a zigzag chain. Its area (shaded) is a parallelogram with one nearest-neighbor side $\boldsymbol\delta_j$ and one second-neighbor side $\mathbf a=\boldsymbol\delta_j-\boldsymbol\delta_k$. The six pairwise contractions fall into three classes: nearest-neighbor bonds (thick), same-sublattice second-neighbor pairs (dashed), and the long diagonal (dotted). The cluster contains two A's and two B's, so it falls into the class of models simulatable with Eq. (\ref{eq:theformula}).}\label{fig:honeyZ}
\end{figure}
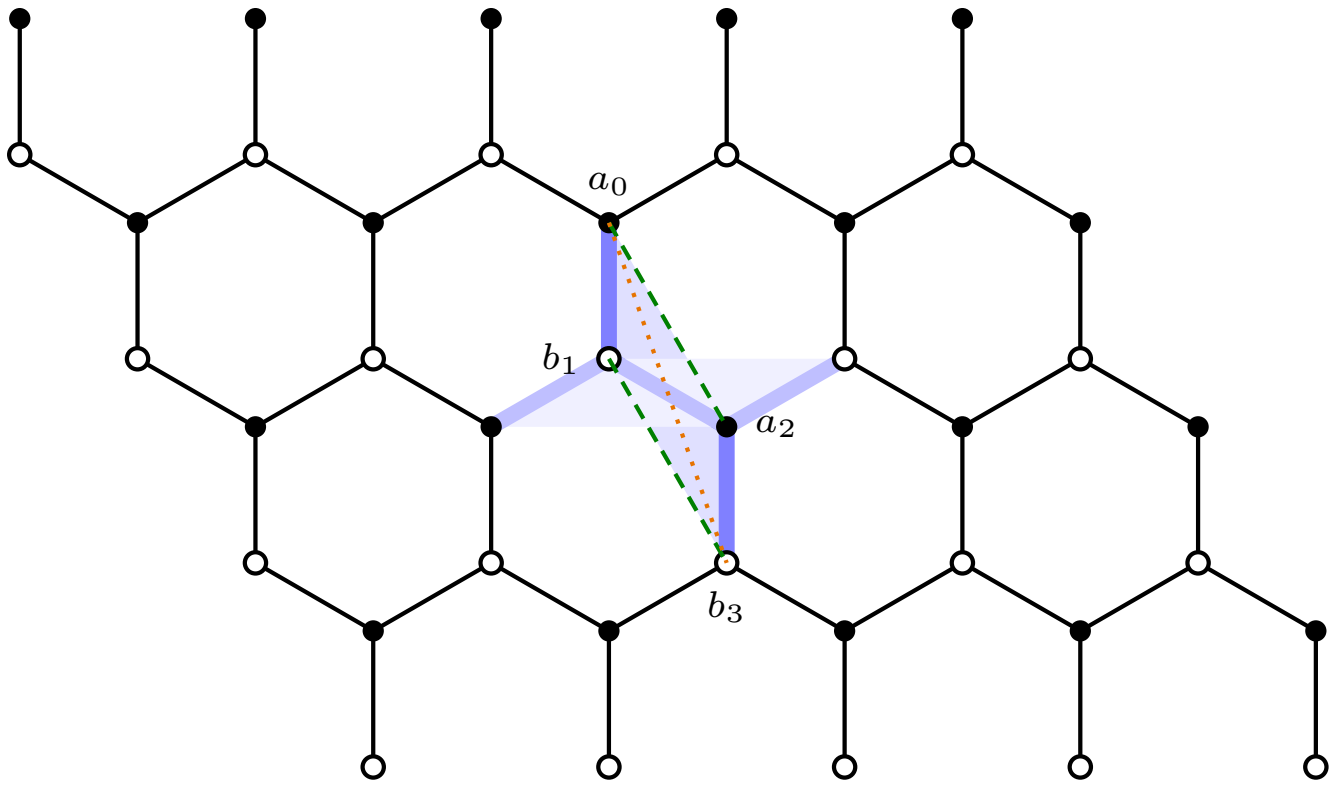

 The model consists of a quadratic Majorana ``free'' term and four-fermi interaction terms made up of four-site parallelograms with two sites on each sublattice, along the zigzag directions of the Honeycomb lattice:
\begin{equation}
    H = \ii t \sum_{\mathbf{R},j} \gamma_{\mathbf{R}} \gamma_{\mathbf{R}+\boldsymbol\delta_j} + g \sum_{\mathbf{R},\Parallelogramm} \gamma_{a_0} \gamma_{b_1} \gamma_{a_2}\gamma_{b_3},
    \label{zigzag}
\end{equation}
The sites in the four-fermi term are $a_0 = \mathbf{R}, b_1 = \mathbf{R} + \boldsymbol\delta_j, a_2 = \mathbf{R} + \mathbf{a},$ and $b_3 = \mathbf{R} + \boldsymbol\delta_j + \mathbf{a},$ where $\mathbf{a} = \boldsymbol\delta_j-\boldsymbol\delta_k$ $(k \neq j)$, one of the six second-neighbor vectors. Figure \ref{fig:honeyZ} highlights two such parallelograms: every site $\mathbf{R}$ is $a_0$ for six plaquettes. The model is antiperiodic in the $\mathbf{a}_1$ direction and periodic in the $\mathbf{a}_2$ direction, as this was empirically chosen in order to minimize the sign problem. It removes the zero modes at the Dirac points when 3 divides L, giving the simulation the mildest sign, consistent behavior with our square lattice calculations in \cite{johnston2026}.

This model is invariant under an effective time-reversal transformation \cite{FidkowskiKitaev2010}:
\begin{equation}
\mathcal{T}\,\gamma_{A,\mathbf{R}}\,\mathcal{T}^{-1} = \gamma_{A,\mathbf{R}},
\qquad
\mathcal{T}\,\gamma_{B,\mathbf{R}}\,\mathcal{T}^{-1} = -\gamma_{B,\mathbf{R}},
\qquad
\mathcal{T}\,i\,\mathcal{T}^{-1} = -i,
\end{equation}
in contrast to the previously studied Majorana-Hubbard honeycomb lattice model, which involved a ``Y'' interaction that included three sites on one sublattice and one on the other, breaking time-reversal \cite{LiFranz2018}.

Using the parton decomposition of \cite{Kitaev_2006}, we can relate this model to a flux-free interacting Kitaev Honeycomb model:
\begin{equation}
H = -t \sum_{\langle ij\rangle_a} \sigma^a_i \sigma^a_j \;-\; g \sum_{\mathbf{R},\text{\Parallelogramm}} \sigma^a_{a_0}\sigma^a_{b_1}\sigma^a_{a_2}\sigma^a_{b_3},
\end{equation}
where each bond $\left\langle ij\right\rangle_a$ is associated with an index $a=1,2,$ or $3$, and $\sigma^1,\sigma^2,$ and $\sigma^3$ are the $x$, $y$, and $z$ Pauli matrices, respectively. The details are given in Appendix Section \ref{kitaevmagnet}.

\subsection{Low Energy Theory and Masses}
The free term of the Hamiltonian may be written in momentum space as
\begin{equation}
H_0 = {\sum_{\mathbf{k}}}' \Psi^\dagger_\mathbf{k} h(\mathbf{k}) \Psi_\mathbf{k}, \qquad h(\mathbf{k}) = \left(\begin{array}{cc} 0 & 2\ii t f(\mathbf{k})\\ -2\ii t f(\mathbf{k})^* & 0\end{array}\right), \qquad \Psi_\mathbf{k} = \left(\begin{array}{c}\gamma_{A,\mathbf{k}}\\\gamma_{B,\mathbf{k}}\end{array}\right),
\end{equation}
where $f(\mathbf{k})= \sum_j e^{i\mathbf{k}\cdot e_j}$ and the primed sum runs over half the Brillouin zone. Complex fermions on this lattice would have two Dirac cones, at the corners $\pm\mathbf{K}=\pm(4\pi/3, 0)$ of the Brillouin zone \cite{Semenoff1984,CastroNeto2009}. Here for Majorana fermions the half of the Brillouin zone may be chosen to contain $\mathbf{K}$ and then it will not have $-\mathbf{K}$. Thus the Majorana free model on the Honeycomb lattice has a single Dirac cone of complex fermions.

The low energy theory of the free terms in this model is then given (in a suitable basis) by
\begin{equation}
H_0 \approx \sum_{\mathbf{p}} \psi_{\mathbf{p}}^\dagger (v \mathbf{p}\cdot \mathrm{\sigma}) \psi_{\mathbf{p}}, \qquad \mathbf{p}\cdot \mathbf{\sigma} = p_x \sigma_x + p_y\sigma_y.
\end{equation}
It is written in terms of one two-component Dirac fermion $\psi = (\psi_1,\psi_2)^T$, where $\mathbf{p}$ is momentum relative to the Dirac point $\mathbf{K}$. There are three bilinear terms that anticommute with this Hamiltonian and thus constitute mass terms. They are $\psi^\dagger \sigma_z \psi$, which corresponds to the Haldane mass and is odd under time reversal, and then a doublet of masses $\psi_1\psi_2, \psi_1^{\dagger }\psi_2^{\dagger}$, which correspond to the Kekul\'e mass and exchange with each other under a time-reversal transformation.

We can further see which mass terms should be enhanced versus suppressed with increasing $g$ by noting that for the low-energy theory, the physics is governed by behavior close to the Dirac point, $\mathbf{K}$:
\begin{equation}
\gamma_{a_0}\gamma_{b_1}\gamma_{a_2}\gamma_{b_3} = \left(i\gamma_{a_0}\gamma_{a_2}\right)\left(i\gamma_{b_1}\gamma_{b_3}\right),
\qquad
i\,\gamma_{s,\mathbf{R}}\,\gamma_{s,\mathbf{R}+\mathbf{a}} \simeq -2\sin(\mathbf{K}\cdot\mathbf{a})\left(n_s(\mathbf{R}) - \tfrac12\right),
\end{equation}
where $ n_s(\mathbf{R}) = \psi_s^\dagger(\mathbf{R})\,\psi_s(\mathbf{R})$ and $\gamma_{s,\mathbf{R}} \simeq e^{i\mathbf{K}\cdot\mathbf{R}}\psi_s(\mathbf{R}) + \mathrm{h.c.}$ with $s=1,2$ labeling the $A$, $B$ sublattices. For each of the six second-neighbor vectors, $\sin^2(\mathbf{K}\cdot\mathbf{a})=3/4$, so we can write the interaction for the low energy theory as
\begin{equation}
H_{\rm int} \simeq 18\,g \sum_{\mathbf{R}} \left(n_1(\mathbf{R}) - \tfrac12\right)\left(n_2(\mathbf{R}) - \tfrac12\right)
= \frac{9g}{2} \sum_{\mathbf{R}} \left(\Delta^{\dagger}(\mathbf{R})\Delta(\mathbf{R}) + \Delta(\mathbf{R})\Delta^{\dagger}(\mathbf{R}) - M^{2}(\mathbf{R})\right) ,
\end{equation}
where $M = \psi^{\dagger}\sigma_z\psi, \Delta = \psi_1\psi_2$. Here we explicitly see that for $g> 0$ simulations, the interaction term will lower the energy of the Haldane mass and increase the energy of the Kekul\'{e} mass, which we will test nonperturbatively with our numerics. 

\subsection{Observables}

\begin{figure}
    \centering
    \resizebox{0.8\textwidth}{!}{
    \input{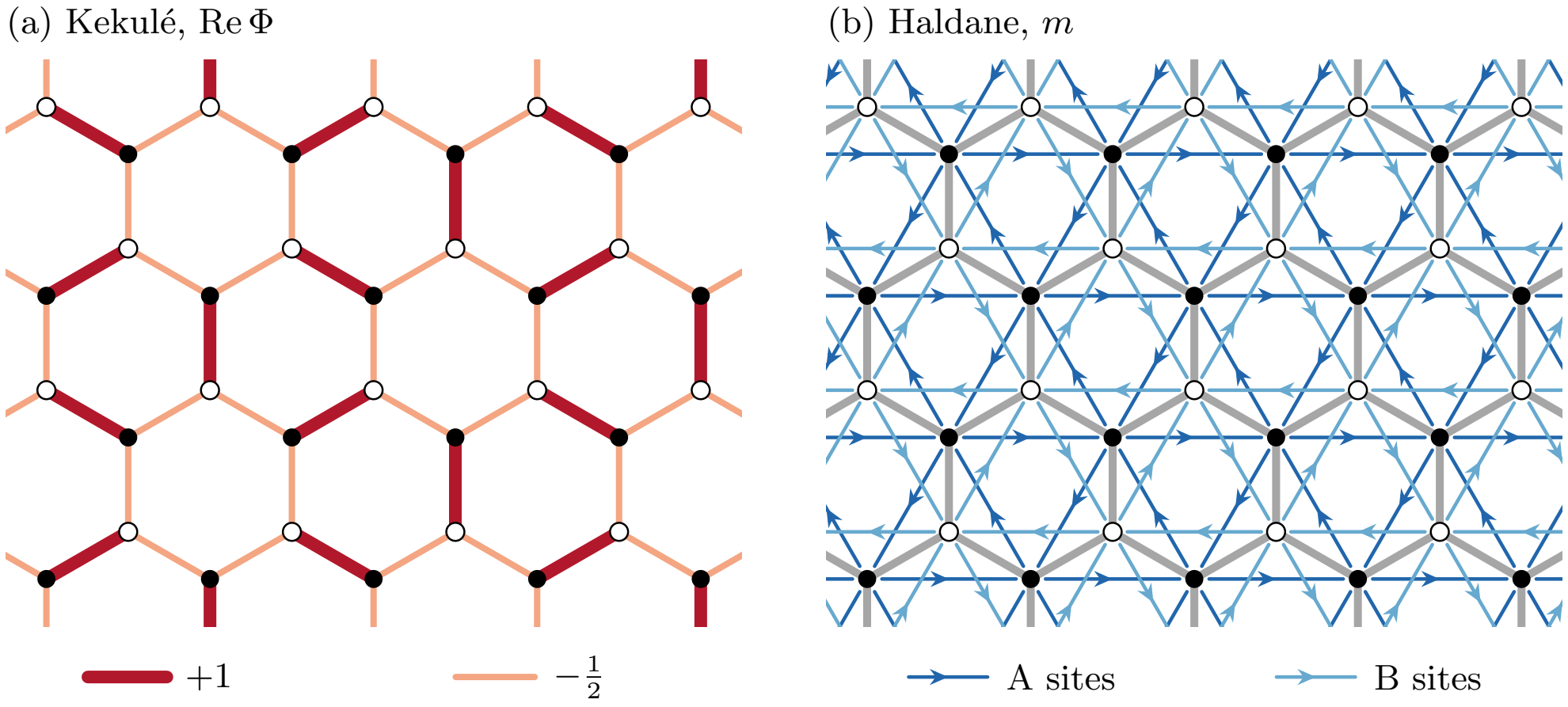}}
    \caption{(a) Illustration of the real part of the Kekul\'e order parameter, $\mathrm{Re}\,\Phi$: the color of each bond indicates its $\mathrm{Re}\,\Phi$ weight: red (thick) is $+1$, and orange (thin) is $-1/2$. (b) Illustration of the Haldane mass order parameter, $m$: each arrow indicates the imaginary hopping between second-nearest-neighbors on the A (dark) or B (light) sublattice. The Haldane mass term is chiral: within a hexagon, following the arrows around the triangles formed by the three A sites or three B sites picks up a phase of $\pi/2$,
    and reversing the direction of travel picks up the opposite phase.} 
    \label{mass_patterns}
\end{figure}

We define the observables relevant to the Haldane and Kekul\'{e} masses by first giving bond operator definitions:
\begin{equation}
h_j(\mathbf{R}) = \ii \gamma_{A,\mathbf{R}} \gamma_{B,\mathbf{R+e_{j}}}.
\end{equation}

We can build correlation functions for the different mass terms (Kekul\'e and Haldane) with
\begin{equation}
\begin{aligned}
C_K(d\mathbf{R}) &= \frac{1}{2} \mathrm{Re} \left\langle \Phi(\mathbf{R})^\dagger \Phi(\mathbf{R}+d\mathbf{R})\right\rangle = \frac{1}{2} \mathrm{Re}\left[\omega^{dn_1-dn_2}\sum_{j,k}\omega^{k-j}C^c_{jk}(d\mathbf{R})\right] \\
C_H(d\mathbf{R}) &= \tfrac12\,\big\langle m(\mathbf{R})\,m(\mathbf{R}+d\mathbf{R})\big\rangle
\end{aligned}
\end{equation}
where $\omega^{n_1-n_2} = e^{-\ii\mathbf{K}\cdot\mathbf{R}}$, and $d\mathbf R = dn_1\mathbf a_1 + dn_2\mathbf a_2$. The correlators are then defined as
\begin{equation}
C^c_{jk}(d\mathbf{R}) = C_{jk}(d\mathbf{R}) - \left\langle h_j\right\rangle \left\langle h_k\right\rangle, \qquad C_{jk}(d\mathbf{R}) = \frac{1}{L^2} \sum_\mathbf{R} \left\langle h_j(\mathbf{R}) h_k(\mathbf{R}+d\mathbf{R})\right\rangle,
\end{equation}
and $\Phi$ and $m$ give the order parameters for the Kekul\'e and Haldane masses respectively when averaged over all sites $\mathbf{R}$. At a single site they are given by
\begin{equation}
\begin{aligned}
\Phi(\mathbf{R}) &= \ii \omega^{n_1-n_2}\gamma_{A,\mathbf{R}}\left[\omega \gamma_{B,\mathbf{R}} +\omega^2\gamma_{B,\mathbf{R}-\mathbf{a}_1}+\gamma_{B,\mathbf{R}-\mathbf{a}_2}\right],\\
m(\mathbf{R}) &= \ii \gamma_{A,\mathbf{R}}\left[ \gamma_{A,\mathbf{R}+\mathbf{a}_1} +\gamma_{A,\mathbf{R}+\mathbf{a}_2-\mathbf{a}_1}+\gamma_{A,\mathbf{R}-\mathbf{a}_2}\right]-\ii \gamma_{B,\mathbf{R}}\left[ \gamma_{B,\mathbf{R}+\mathbf{a}_1} +\gamma_{B,\mathbf{R}+\mathbf{a}_2-\mathbf{a}_1}+\gamma_{B,\mathbf{R}-\mathbf{a}_2}\right],
\end{aligned}
\end{equation}
with $\omega = e^{2\pi \ii /3}$. Figure \ref{mass_patterns} illustrates such orderings. The bond observables in terms of Green's functions are given by
\begin{equation}
\begin{aligned}
\left\langle h_b\right\rangle = \ii s_b G_{AB},\qquad \left\langle h_b h_c \right\rangle = -s_b s_c \left[G_{AB} G_{A'B'} -G_{AA'} G_{BB'}+G_{AB'} G_{BA'}\right],
\end{aligned}
\end{equation}
where $s_b=\pm 1$, and is $1$ except for if it wraps around the lattice in the $\mathbf{a}_1$ direction.

From here we can compute structure factors $S_X$ and RG-invariant correlation ratios $R_X$ for each order parameter $X$
(using momentum $\mathbf{q} = q_1\mathbf{b}_1 + q_2\mathbf{b}_2$):
\begin{equation}
\begin{aligned}
S_X(\mathbf{q}) &= \sum_{d\mathbf{R}} \cos(\mathbf{q}\cdot d\mathbf{R}) C_X(d\mathbf{R}),\qquad \mathbf{q}\cdot d\mathbf{R} = 2\pi(q_1 dn_1 + q_2 dn_2)\\
R_X &= 1-\frac{\frac{1}{3}\sum^3_{i=1}S_X(\delta\mathbf{q}_i)}{S_X(0)}, \qquad \delta\mathbf{q}_1 = \frac{\mathbf{b}_1}{L},\quad   \delta\mathbf{q}_2=\frac{\mathbf{b}_2}{L},\quad \delta\mathbf{q}_3=-\frac{\mathbf{b}_1 +\mathbf{b}_2}{L}.
\end{aligned}
\end{equation}

\begin{figure}
    \centering
    \includegraphics[width=0.3\linewidth]{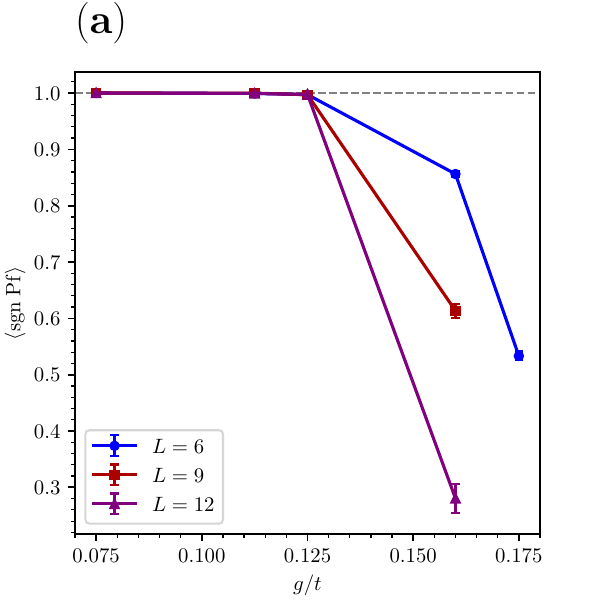}
    \includegraphics[width=0.625\linewidth]{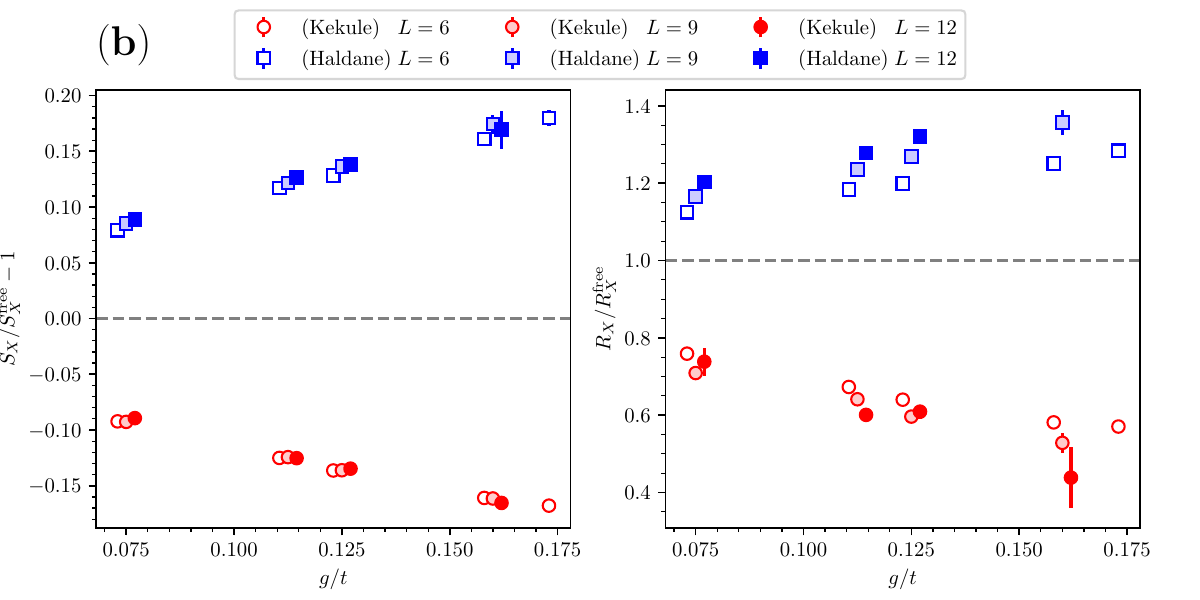}
    \caption{(a) Average sign at $\beta t = 0.7L$ versus $g/t$ with APBC in the $\mathbf a_1$ direction and PBC in the $\mathbf a_2$ direction. The sign is unity up to $g\simeq 0.125t$, then decays with volume. (b) The deviation of the structure factors $S_X\equiv S_X(\mathbf0)$ (left) and the ratio of correlation ratios $R_X$ (right) from the free theory ($T=0$ for the free theory) at lattice sizes $L = 6,9,12$, plotted against the coupling strength $g/t$. The dashed line represents no deviation from free theory. Points of different $L$ are slightly offset by $\pm0.002$ to improve visibility. Points with errors at or above 0.1 are not included.}
    \label{fig:sign_landscape/struct_factor_corr_ratio}
\end{figure}

\subsection{Numerical Results}
The Zigzag Majorana-Hubbard model, defined in Eq.~\eqref{zigzag}, can be rewritten up to a constant as
\begin{equation}
H = -\mu \sum_{\mathbf{R},\Parallelogramm} D_{\Parallelogramm},
\qquad
D_{\Parallelogramm} = \left(1 - \ii\alpha\, s_{a_0 b_1}\gamma_{a_0}\gamma_{b_1}\right)
                      \left(1 - \ii\alpha\, s_{a_2 b_3}\gamma_{a_2}\gamma_{b_3}\right),
\label{zigzag_bags}
\end{equation}
where $\mu = t^2/16g$ and $\alpha = 4g/t$. The sum runs over the $6L^2$ parallelograms described earlier. The factor $s_{ij}=\pm1$ is $-1$ only for bonds that cross the antiperiodic boundary. This puts the Hamiltonian in a Fermion Bag-amenable format and allows us to apply the technique in the same way we did for the square lattice Majorana-Hubbard model in \cite{johnston2026}.

Figure \ref{fig:sign_landscape/struct_factor_corr_ratio} gives numerical results from the Fermion Bag simulations. In plot (a) we see the sign-problem landscape as a function of the coupling $g$. The sign problem is so mild that it can effectively be ignored until $g/t \geq 0.125$. Note that this is a much smaller window than what we found for the standard square lattice Majorana-Hubbard model in \cite{johnston2026}, which limits what we are able to study for this model. The plots in (b) show the structure factors $S_X\equiv S_X(\mathbf0)$ and RG-invariant ratios relative to the free theory for the Haldane and Kekul\'e masses. Here we see a growing enhancement of the Haldane structure factor/RG ratio relative to the free theory with increasing $g$, and a growing suppression of the Kekul\'e structure factor/RG ratio relative to the free theory with increasing $g$. This suggests that if the semimetal becomes gapped at larger g, the Haldane mass is the channel the interaction favors, as our low energy results suggested. In this weaker coupling window we have a stable semimetal made up of one flavor of free two-component Dirac fermions for $g/t < 0.125$, similar to what we see for couplings $g/t<1.25$ in the square lattice Majorana-Hubbard model \cite{AffleckRahmaniPikulin2017,johnston2026}. The Zigzag Majorana-Hubbard model results involving a semimetal phase and a potentially finite $g_c$ which would open up a Haldane massive phase are different from those of the ``Y'' interaction model of \cite{LiFranz2018}. That model, due to its breaking of time-reversal in the interaction term, becomes gapped with a Haldane mass for arbitrarily small $g>0$.



\section{Discussion}\label{sec:Discussion}
Here we have introduced a new stable Pfaffian formula for computing the partition function weights for Hamiltonian models that are written in terms of Majorana operators. We have proven it through Grassmann integration, and also shown that it is equivalent to the Matchgate formula, developed in Quantum Information, which has variants found in Nuclear Physics and Condensed Matter Physics. In contrast to the stable versions of the Matchgate formula and its variants, this formula grows with the number of bond insertions $k$ in a partition function expansion. The stable forms of the other formulas would grow as $k\times \mathrm{Vol.}$

This makes this formula useful for stable removal of the sign ambiguity for Majorana fermion calculations. We summarized how to incorporate this formula into QMC simulations and then demonstrated its utility in simulating a new model: the Zigzag Majorana-Hubbard model, which is defined on a honeycomb lattice and is time-reversal-even in its four-fermi interactions. With the use of this formula, we performed stable calculations with the efficient Fermion Bag technique going into a sign-problematic regime and showed that with increasing coupling $g$ the Haldane order parameter is enhanced, and we are in an extended semimetal phase. We thus have nonperturbative numerical evidence that any massive phase would occur due to spontaneous symmetry breaking at some finite coupling $g_c$, likely with Haldane mass ordering. This is in contrast to the already studied Majorana-Hubbard honeycomb model that broke time-reversal symmetry and was massive in the Haldane channel for arbitrarily small $g>0$ \cite{LiFranz2018}.

Future directions include implementing unequal-time correlation functions in order to extract energy gaps in the Pfaffian QMC picture as well as potential generalizations of the formula beyond bilinear terms. Another direction involves a simulation that sums over the various flux sectors (all combinations of $t$ hopping terms), because this would allow for simulation of the full spin model at finite temperature. Finally, it would also be interesting to study other geometries of these Majorana-Hubbard models as well as other symmetry classes, such as triangular vortex lattices and the $SO(N)$ models of Janssen and Seifert in \cite{JanssenSeifert2022}.

\textbf{Acknowledgements}
Computations were performed using the Wake Forest University (WFU) High Performance Computing
Facility, a centrally managed computational resource available to WFU researchers including
faculty, staff, students, and collaborators. Claude was used to check the validity of the proof of the Pfaffian formula as well as sketch the connection to the matchgate formula. It was also used for literature search, outlining advice, consistency checks, and to modify the Fermion Bag code to the honeycomb Majorana context.

\bibliography{main}

\section{Appendix}\label{sec:Appendix}
\counterwithin{equation}{subsection}
\subsection{Review of Grassmann Algebra and Integration}\label{Appendix:Grassmann Review}
As Section \ref{subsec:Proof}, Section \ref{sec:Matchgate}, and many parts of this Appendix make extensive use of Grassmann integrals, we give a quick summary of Grassmann generators, their algebra, and Grassmann integration.

\subsubsection{Grassmann generators and Grassmann functions}

A Grassmann algebra with generators $\xi_1,\ldots,\xi_N$ is the associative algebra over $\mathbb C$ with anti-commutative generators $\xi_\mu\xi_\nu = -\xi_\nu\xi_\mu$. The elements of these algebras have a unique expansion $X = \sum_{T\subseteq[N]} x_{T}\xi_T$, where $\xi_T$ is the product $\prod_{t\in T}\xi_t$ for $t$ increasing to the right. We define $X$ to be \textit{even} (\textit{odd}) if all nonzero coefficients have the cardinality of $|T|$ even (odd). These coefficients may themselves be written in terms of the generators of other Grassmann algebras, if any are present. A few key properties of elements of Grassmann algebras:
\begin{enumerate}
    \item[(a)] Even elements commute with all elements. This is because anti-commuting a single generator through $2p$ other generators costs a sign of $(-1)^{2p}=1$, and any monomial elements sharing a generator with the commuting element will have shared generators square to zero, resulting in trivial commutation.
    \item[(b)] If $X$ has no constant term (i.e. the coefficient $x_{\varnothing} = 0$), then there is some power $j\leq N+1$ such that $X^j = 0$.
    \item[(c)] The Taylor expansion of an analytic function $f:\mathbb C\to\mathbb C$ is well-defined for elements in the algebra: $f(X) = \sum_{j\geq 0} f^{(j)}(0)X^j/j!$. 
    \item[(d)] One of the most useful Taylor expansions is that of the exponential function: $e^X = \sum_{j\geq 0}X^j/j!$, and in particular if $X^2 = 0$ (e.g. $X = -i\alpha\xi_i\xi_j$), then $e^X = 1+X$.
    \item[(e)] If $X$ and $Y$ are even, then it follows from (a) that $e^{X+Y} = e^Xe^Y$. In particular, $\prod_{X}(1+X) = \exp(\sum_X X)$ whenever each $X$ is even with $X^2 = 0$.
\end{enumerate}

\subsubsection{Grassmann integration}
The Grassmann integral (also called the Berezin integral) over a generator $\xi_\mu$ is defined as a linear map (denoted $\int d\xi_\mu$) with the following properties
\begin{equation}
    \int d\xi_\mu 1 = 0,\qquad \int d\xi_\mu \xi_\nu = \delta_{\mu\nu}, \qquad \int d\xi_\mu (\xi_\nu X) = \delta_{\mu\nu}X - \xi_\nu\int d\xi_\mu X.
\end{equation}
We may understand $\int d\xi_\mu$ as being equivalent to the left derivative $\partial/\partial\xi_\mu$. Integrals over multiple generators are written with one integral sign, and ``differentials'' anti-commute as $\int d\xi_\mu d\xi_\nu = -\int d\xi_\nu d\xi_\mu$. In multi-generator integrals, the integral over the rightmost differential is carried out first. Other sources may equate the integrals with the \textit{right}-derivative, and the differentials would be placed on the right with the left-most differential indicating which integration goes first. Oftentimes, strings of differentials (called \textit{measures}) will be abbreviated using something like $\mathcal D\xi$ or $[d\xi]$. In this paper, we use the notation:
\begin{equation}
    \leftD{\xi} = d\xi_1d\xi_2\cdots d\xi_{N},
    \qquad
    \rightD{\xi} = d\xi_Nd\xi_{N-1}\cdots d\xi_{1}.
\end{equation}
That is, the arrow points to where the differential with the lowest index value resides in the measure, with differentials with higher values of the index appearing sequentially in the other direction. In what follows, $[d\xi]$ with no arrow indicates the ordering of the measure does not matter for the identity in question. Some properties of the Grassmann integral which follow are:
\begin{enumerate}
    \item[(a)] If $X = \sum_{T\subseteq [N]} \xi_Tx_T$ with coefficients placed to the right of the generators, then $\int\rightD{\xi} X = x_{[N]}$, the coefficient of $\xi_1\xi_2\cdots\xi_N$.
    \item[(b)] For two disjoint sets of $N$ and $N'$ generators $\xi_\mu$ and $\psi_\nu$, $\int[d\xi]\int[d\psi] = (-1)^{NN'}\int[d\psi]\int[d\xi]$ . In particular, if either of $N$ or $N'$ are even, then the order of integration may freely be switched at no cost.
    \item[(c)] The cost of reversing the order a measure of $N$ generators is $\rightD{\xi} = (-1)^{N(N-1)/2}\leftD\xi$. For $N=2k$, the sign is $(-1)^k$.
\end{enumerate}

\subsubsection{Useful Grassmann Integral Relations}\label{appendix:useful_relations}
\textbf{Gaussian integrals as Pfaffians} (Prop. A.13 of \cite{CARACCIOLO2013474}) Let $\xi = (\xi_1 \;\; \xi_2 \;\; \cdots \;\; \xi_{N})^T$ be a vector of $N$ Grassmann generators, and $M$ be an $N\times N$ dimensional anti-symmetric matrix with complex entries. Then
\begin{equation}\label{eq:Pfaffian}
    \int\leftD{\xi} \exp\pnths{-\frac12\xi^TM\xi} = \int\rightD{\xi} \exp\pnths{\frac12\xi^TM\xi} = \begin{cases}
        \Pf(M), & \text{$N$ even},\\
        0, & \text{$N$ odd},
    \end{cases}
\end{equation}
where $\Pf$ denotes the \textit{Pfaffian} of the matrix $M$ (see Section \ref{appendix:Pfaffians} for more on Pfaffians). 

\textbf{Linear change of generators} (Prop. A.10 of \cite{CARACCIOLO2013474}) For any $N\times N$ matrix $T$ and Grassmann vector $\xi$ of $N$ generators, we can perform a linear change of generators according to
\begin{equation}\label{eq:linearCoV}
    \int [d\xi] F(T\xi) = \det(T)\int[d\xi] F(\xi).
\end{equation}
In particular, if $T$ is invertible then the substitution $\eta = T\xi$ will result in $[d\eta] = [d\xi]/\det(T)$.

\subsection{Pfaffians}\label{appendix:Pfaffians}
\subsubsection{Definition} 
Let $A$ be a $2m\times 2m$ anti-symmetric matrix. Then the \textit{Pfaffian} of $A$ is explicitly given by
\begin{equation}\label{eq:formal_definition_Pfaffian1}
    \Pf(A) = \frac1{2^mm!}\sum_{\sigma\in S_{2m}}\mathrm{sgn}(\sigma)\prod_{i=1}^m A_{\sigma(2i-1),\sigma(2i)},
\end{equation}
where $S_{2m}$ is the symmetric group of permutations on a set of $2m$, and $\mathrm{sgn}(\sigma)=\pm1$ is the \textit{signature} of a permutation, giving a $+1$ if the permutation requires an even number of transpositions and $-1$ otherwise. The Pfaffian of an odd-dimensional matrix is defined to be zero.

The definition can be restated as such: a \textit{perfect matching} $\pi$ of the set $[2m]$ is a partition into ordered pairs $\pi = \set{(a_1,b_1),\ldots(a_m,b_m)}$ such that $a_i<b_i$ for each $i\in[m]$. Then
\begin{equation}\label{eq:formal_definition_Pfaffian2}
    \Pf(A) = \sum_{\pi} \mathrm{sgn}(\pi)\prod_{s=1}^{m}A_{a_sb_s},
\end{equation}
where $\mathrm{sgn}(\pi)$ is the signature of the permutation $(1,2,\ldots,2m)\mapsto(a_1,b_1,\ldots,a_m,b_m)$ corresponding to $\pi$.

To provide an example calculation, we give the Pfaffian of generic anti-symmetric $2\times2$ and $4\times 4$ matrices:
\begin{equation}\label{eq:Pf(D)}
    \Pf\begin{pmatrix}
        0 & a \\ -a & 0
    \end{pmatrix} = \Pf(a\mathcal D) = a,\qquad \Pf\begin{pmatrix}
         0 &  a &  b & c \\ 
        -a &  0 &  d & e \\
        -b & -d &  0 & f \\
        -c & -e & -f & 0
    \end{pmatrix} = af - be + cd 
\end{equation}

\subsubsection{Properties of Pfaffians}

\textbf{Pfaffian of a constant multiple of a matrix} For the $2m\times2m$ anti-symmetric matrix $A$, it is immediately clear from Eqs. \eqref{eq:formal_definition_Pfaffian1} and \eqref{eq:formal_definition_Pfaffian2} that $\Pf(cA)=c^m\Pf(A)$. In particular, $\Pf(-A) = (-1)^m\Pf(A)$.

\textbf{Determinant as the square of a Pfaffian} For the $2m\times2m$ anti-symmetric matrix $A$, we have $\Pf(A)^2 = \det(A)$. This is a classical result, and was originally discovered by Cayley in 1849 \cite{Cayley1849}.

\textbf{Congruence transformation} For any $2m\times 2m$ complex matrices $A,B$ with $A$ anti-symmetric, we have
\begin{equation}\label{eq:congruence-transform} 
    \Pf(B^TAB) = \det(B)\Pf(A)
\end{equation}
To see why, let $\xi$ be a Grassmann vector of $2m$ generators, we can use Eqs. \eqref{eq:Pfaffian} and \eqref{eq:linearCoV}:
\begin{equation*}
    \Pf(B^TAB) = \int\rightD{\xi} \exp\pnths{\frac12\xi^TB^TAB\xi} = \det(B)\int\rightD{\xi} \exp\pnths{\frac12\xi^TA\xi} = \det(B)\Pf(A)
\end{equation*}

\textbf{Pfaffian of a direct sum of matrices} For any $A = A_1\oplus A_2$ with $A_1,A_2$ anti-symmetric matrices with size $2n$ and $2m$, respectively, we have 
\begin{equation}\label{eq:direct_sum_Pfaffian}
    \Pf(A) = \Pf(A_1)\Pf(A_2)
\end{equation}
To see why, taking two sets of Grassmann generators $\xi$ and $\zeta$ of size $2n$ and $2m$ respectively and the compound Grassmann vector $X = (\xi^T , \zeta^T)^T$, we have
\begin{equation*}
    \Pf(A) = \int \rightD X \exp\pnths{\frac12 X^TAX} = \int \rightD\zeta\rightD\xi \exp\pnths{\frac12\xi^TA_1\xi + \frac12\zeta^TA_2\zeta} = \Pf(A_1)\Pf(A_2)
\end{equation*}
In particular, it follows, along with Eq. \eqref{eq:Pf(D)}, that
\begin{equation}\label{eq:Pf((+)D)}
    \Pf\pnths{\bigoplus_{i=1}^n a_i\mathcal D} = \prod_{i=1}^n\Pf\pnths{a_i\mathcal D} = a_1a_2\cdots a_n
\end{equation}

\textbf{Pfaffian of an inverse matrix} For any invertible $2m\times 2m$ anti-symmetric matrix $A$, we have
\begin{equation}\label{eq:inverse_Pfaffian}
    \Pf(A^{-1}) = \frac{(-1)^m}{\Pf(A)}
\end{equation}
This follows directly from Eq. \eqref{eq:congruence-transform} with $B = A^{-1}$:
\begin{equation}
    \det(A^{-1})\Pf(A) = \Pf((A^{-1})^TAA^{-1}) = \Pf((A^{T})^{-1}) = \Pf(-A^{-1}) = (-1)^m\Pf(A^{-1})
\end{equation}
Eq. \eqref{eq:inverse_Pfaffian} can be recovered from $\det(A^{-1})\Pf(A) = (-1)^m\Pf(A^{-1})$ by moving $(-1)^m$ to the other side and writing $\det(A^{-1}) = \Pf(A)^{-2}$.

\textbf{Schur complement for Pfaffians} (Prop. B.8 of \cite{CARACCIOLO2013474}) Let $\mathcal N$ be an anti-symmetric block matrix with square blocks $A,B$ and rectangular block $C$, with
\begin{equation}
    \mathcal N = \begin{bmatrix}
        A & C \\ -C^T & B
    \end{bmatrix}
\end{equation}
Then if $A$ is invertible,
\begin{equation}\label{eq:decomp_1}
    \Pf(\mathcal N) = \Pf(A)\Pf(B + C^TA^{-1}C)
\end{equation}
and if $B$ is invertible,
\begin{equation}
    \Pf(\mathcal N) = \Pf(B)\Pf(A + CB^{-1}C^T)
\end{equation}\label{eq:decomp_2}
In particular if both $A$ and $B$ are invertible, this gives us the relation
\begin{equation}\label{eq:Pfaffian_inversion}
    \Pf(A)\Pf(B + C^TA^{-1}C) = \Pf(B)\Pf(A + CB^{-1}C^T)
\end{equation}
\subsection{Justification for Ignoring Degenerate (i.e. Trivial / Label-Matching) Binomials}\label{appendix:Justification for Ignoring}
We define a ``degenerate'' binomial as any $(\idop-\ii\alpha_\tau\gamma_{i_\tau}\gamma_{j_\tau})$ which can be simplified to a (complex) constant times the identity. There are two cases for which this might occur: the trivial case with $\alpha_\tau = 0$, where the binomial becomes $\idop$, or the label-matching case with $i_\tau = j_\tau$, where $\gamma_{i_\tau}\gamma_{j_\tau} = \idop$ and the binomial becomes $(1-\ii\alpha_\tau)\idop$. In the trivial case, $H_{l_\tau} = \idop$, and since any identity operators produced by the expansion Eq. \eqref{eq:partitionfunction} do not make it into the partition function to begin with, we never need to worry about this case in practice.

To deal with the label-matching case, we can simply take $\lambda^k \to \prod_{\tau=1}^k\lambda(1-\ii\alpha_\tau\delta_{i_\tau,j_\tau})$ and re-write the remaining product of binomials to skip over these $\tau$. In effect, this absorbs the complex constant $(1-\ii\alpha_\tau)$ from the offending binomial into the coefficient $\lambda^k$, after which what remains of the binomial is the identity, and so is trivial and may be skipped over without loss. We assume that this process is always carried out before calculating any traces, justifying our assumptions that $\alpha_\tau \neq 0$ and $i_\tau \neq j_\tau$ for all $H_{l_\tau}$.

\subsection{Proof of Traces of Majorana Products}\label{appendix:Proof of Traces of Majorana Products}
Let $\Gamma = \gamma_{\ell_1}\cdots\gamma_{\ell_n}$ be an arbitrary product of Majorana operators with potentially repeating labels. We claim that $\Tr(\Gamma) = 0$ if and only if at least one Majorana operator enters $\Gamma$ an odd number of times. We assume that the Hilbert space permits $2d$ distinct Majorana operators, which may be physically associated with $d$ fermionic modes.

Let $M$ be the number of distinct Majorana operators entering $\Gamma$ an odd number of times, implying $0\leq M\leq 2d$. If $M$ is odd, then $0<M<2d$ and we are guaranteed that there is at least one operator $\gamma^*$ which is \textit{not} included in the product $\Gamma$ an odd number of times. There is an overall odd number of Majorana operators within $\Gamma$ that $\gamma^*$ will anti-commute with, and so $\gamma^*$ will anti-commute with $\Gamma$ as a whole. Using the cyclic property of the trace and the property $(\gamma^*)^2=\idop$, we may write
\begin{align*}
    \Tr(\Gamma) &= \Tr(\gamma^*\underline{\gamma}^*\Gamma) = -\Tr(\gamma^*\Gamma\underline{\gamma}^*) = -\Tr(\underline{\gamma}^*\gamma^*\Gamma) = -\Tr(\Gamma),
\end{align*}
where we have underlined one of the $\gamma^*$'s to more easily visualize its movements through the trace. Hence, if $M$ is odd, then $\Tr(\Gamma) = -\Tr(\Gamma)$ and thus $\Tr(\Gamma) = 0$. 

If instead $M>0$ is even, then we can write $\Gamma = \gamma\Gamma'$, where $\gamma$ is the left-most operator which enters $\Gamma$ an odd number of times, with $\Gamma'$ as the remaining product. There is an overall odd number of Majorana operators within $\Gamma'$ that $\gamma$ will anti-commute with (as $\gamma$ will commute with itself), and so $\gamma$ will anti-commute with $\Gamma'$ as a whole, letting us once again use the cyclic property of the trace to write
\begin{align*}
    \Tr(\Gamma) = \Tr(\gamma\Gamma') = -\Tr(\Gamma'\gamma) = -\Tr(\gamma\Gamma') = -\Tr(\Gamma),
\end{align*}
and so if $M>0$ is even, then $\Tr(\Gamma)=0$.

If $M=0$, however, then all of the operators in $\Gamma$ will have a partner to cancel with, and so $\Tr(\Gamma) \propto \Tr(\idop) \neq 0$. We conclude that if $M > 0$, then $\Tr(\Gamma) = 0$, and if $M = 0$, then $\Tr(\Gamma) \neq 0$. That is, $\Tr(\Gamma) = 0$ if and only if $\Gamma$ contains even a single Majorana operator appearing an odd number of times within $\Gamma$.
\subsection{Inductive Proof for Expansion Term Grassmann Integral}\label{Appendix:Inductive Proof}
We generalize Eq. \eqref{eq:I_ell_integral_integral} to arbitrary constants $z_t\in\mathbb C$, with $z_t\neq 0$:
\begin{equation}
    \mathcal I^{(n)} = \int\leftD{\xi} \exp\pnths{\sum_{t<t'}z_tz_{t'}\xi_{t'}\xi_{t}}, \quad\text{with}\quad \leftD\xi = d\xi_1\cdots d\xi_n.
\end{equation}
It is easy to see that Eq. \eqref{eq:I_ell_integral_integral} can be recovered from this by taking $z_q=e^{-\ii\pi/4}\sqrt{\big.\alpha_{\tau_q^{(\ell)}}}$ and $\xi_q = \xi_{\ell,\tau_q^{(\ell)}}$. We seek to show that
\begin{equation}
    \mathcal I^{(n)} = \begin{cases}
        \displaystyle \prod_{t=1}^nz_t & \text{$n$ even},
        \\
        0 & \text{$n$ odd}.
    \end{cases}
\end{equation}
Suppose $n$ is odd. Then $\leftD{\xi} = d\xi_{1}\cdots d\xi_{n}$ contains an odd number of Grassmann differentials, yet when the exponential integrand is fully expanded, it can only produce terms with an even number of generators. Each non-vanishing Grassmann term produced by the exponential can have at most $n-1$ generators, and so as these all integrate to zero, the integral must be zero for odd $n$.

We define $P^{(n)} = \mathcal I^{(n)}/(\prod_tz_t)$, which we now seek to show equals 1 for all even $n>0$ via induction.

\textit{Base case}: Let $n=2$, then
\begin{align*}
    P^{(2)} &= \frac{\mathcal I^{(2)}}{z_1z_2}
    = \dfrac{1}{z_1z_2}\int d\xi_1d\xi_2 \exp\pnths{z_1z_2\xi_2\xi_1}
    = \dfrac{1}{z_1z_2}\int d\xi_1d\xi_2 \pnths{1+z_1z_2\xi_2\xi_1} = 1
\end{align*}

\textit{Induction}. Let $n\geq 4$, and suppose that $P^{(n-2)} = 1$. Consider $P^{(n)}$:
\begin{align*}
    P^{(n)} &= \frac{1}{z_1\cdots z_n}\int\prod_{t=1}^{n} d\xi_{t} \exp\pnths{\sum_{t'=1}^{n}\sum_{t=1}^{t'-1}z_tz_{t'}\xi_{t'}\xi_{t}}
\end{align*}
We can move the prefactor into the integral by combining every $z_t$ with the corresponding $d\xi_t$:
\begin{align*}
    P^{(n)} &= \int\prod_{t=1}^{n} \frac{d\xi_{t}}{z_t} \exp\pnths{\sum_{t'=1}^{n}\sum_{t=1}^{t'-1}z_tz_{t'}\xi_{t'}\xi_{t}}
\end{align*}
If we define new Grassmann generators $\eta_t = z_t\xi_t$ so that $\prod_t d\eta_t = \prod_t d\xi_t/z_t$ (by Eq. \eqref{eq:linearCoV}), then the substitution of these Grassmann generators results in an integral which contains none of the $z_t$:
\begin{equation*}
    P^{(n)} = \int\prod_{t=1}^{n} d\eta_t \exp\pnths{\sum_{t'=1}^{n}\sum_{t=1}^{t'-1}\eta_{t'}\eta_{t}}
\end{equation*}
We can expand out only those terms in the exponential which contain the Grassmann generator $\eta_n$, and pull $d\eta_n$ out of the product of differentials, to get
\begin{equation*}
    P^{(n)} = \int\pnths{\prod_{t=1}^{n-1} d\eta_t}d\eta_n \prod_{t=1}^{n-1}\pnths{1+\eta_{n}\eta_{t}}\exp\pnths{\sum_{t'=1}^{n-1}\sum_{t=1}^{t'-1}\eta_{t'}\eta_{t}}
\end{equation*}
The product of binomials in the middle is simplified using the following relation:
\begin{equation*}
    \prod_{t}(1+\eta_{n}\eta_{t}) = 1+\eta_{n}\sum_{t} \eta_{t} + \underset{=\,0}{\underbrace{\mathcal O(\eta_{n}^2)}}.
\end{equation*}
Therefore,
\begin{equation*}
    P^{(n)} = \int\pnths{\prod_{t=1}^{n-1} d\eta_t}d\eta_n \pnths{1+\eta_{n}\sum_{t=1}^{n-1}\eta_{t}}\exp\pnths{\sum_{t'=1}^{n-1}\sum_{t=1}^{t'-1}\eta_{t'}\eta_{t}}
\end{equation*}
Next we perform the integration over $\eta_n$. The identity term integrates to zero, yielding
\begin{equation*}
    P^{(n)} = \sum_{t''=1}^{n-1}\int\pnths{\prod_{t=1}^{n-1} d\eta_t} \eta_{t''}\exp\pnths{\sum_{t'=1}^{n-1}\sum_{t=1}^{t'-1}\eta_{t'}\eta_{t}}
\end{equation*}
The standing $\eta_{t''}$ kills any terms coming from the exponential which would contribute a factor $\eta_{t''}$, and so we can freely amend our summations to exclude terms with $t,t' = t''$:
\begin{equation*}
    P^{(n)} = \sum_{t''=1}^{n-1}\int\pnths{\prod_{t=1}^{n-1} d\eta_t} \eta_{t''}\exp\pnths{\underset{(t,t'\neq t'')}{\sum_{t'=1}^{n-1}\sum_{t=1}^{t'-1}}\eta_{t'}\eta_{t}}
\end{equation*}
Integrating out $\eta_{t''}$ requires anti-commuting $d\eta_{t''}$ through $n-1-t''$ differentials, and since $n$ is even this gives an overall sign of $(-1)^{t''-1}$, and we are left with
\begin{equation*}
    P^{(n)} = \sum_{t''=1}^{n-1}(-1)^{t''-1}\int\pnths{\underset{t\neq t''}{\prod_{t=1}^{n-1}} d\eta_t} \exp\pnths{\underset{(t,t'\neq t'')}{\sum_{t'=1}^{n-1}\sum_{t=1}^{t'-1}}\eta_{t'}\eta_{t}}
\end{equation*}
But each of the remaining integrals are just $P^{(n-2)}$, which by the inductive hypothesis is just $1$, and thus
\begin{equation*}
    P^{(n)} = \sum_{t''=1}^{n-1}(-1)^{t''-1} = 1
\end{equation*}
where in the last equality we used Eq. \eqref{eq:alternating_sum} with $a=0$ and $b=n-2$.

Since we know the inductive hypothesis is true for the base case $n=2$, $P^{(n)}$ must be equal to $1$ and so $\mathcal I^{(n)} = \prod_tz_t$ for all even $n>0$. Furthermore, since $\mathcal I^{(n)}=0$ for odd $n$ and $\mathcal I^{(0)} = 1$ trivially, this completes the proof for all $n$:
\begin{equation}
    \mathcal I^{(n)} = \begin{cases}
        \displaystyle\prod_{t=1}^nz_t & \text{$n$ even}
    \\
        0 & \text{$n$ odd}
    \end{cases}
\end{equation}

\subsection{Re-writing the Exponent as a Matrix Product} \label{Appendix:Matrix Product}
We are tasked with finding the matrix $\Amat $ which satisfies
\begin{equation}
    -\frac12\xi^T\Amat \xi = -\sum_{\tau=1}^{k}\xi_{i_\tau}\xi_{j_\tau} -\ii\sum_\ell\sum_{(\tau<\tau')\in \ell}\sqrt{\alpha_{\tau'}}\sqrt{\alpha_\tau}\xi_{\ell_{\tau'}}\xi_{\ell_\tau}
\end{equation}
where we suppress the secondary $\tau$ index for brevity. We begin by expanding the second summation on the right in terms of $i$ and $j$ labels:
\begin{equation}\label{eq:expanded_bond_terms}
\begin{aligned}
    \ii\sum_\ell\!\sum_{(\tau<\tau')\in \ell}\!\!\!\!\sqrt{\alpha_{\tau'}}\sqrt{\alpha_\tau}\,\xi_{\ell_{\tau'}}\xi_{\ell_\tau} \!=\! \sum_{\tau<\tau'}(\ii\sqrt{\alpha_{\tau'}}\sqrt{\alpha_\tau})(\xi_{i_{\tau'}}\xi_{i_\tau}\delta_{i_{\tau'},i_\tau} \!+ \xi_{j_{\tau'}}\xi_{j_\tau,}\delta_{j_{\tau'},j_\tau} \!+ \xi_{i_{\tau'}}\xi_{j_\tau}\delta_{i_{\tau'},j_\tau} \!+ \xi_{j_{\tau'}}\xi_{i_\tau}\delta_{j_{\tau'},i_\tau})
\end{aligned}
\end{equation}
By defining
\begin{equation}
    X_\tau = \begin{pmatrix}\xi_{i_\tau} \\ \xi_{j_\tau}\end{pmatrix},\qquad \mathcal D = \begin{pmatrix}
        0 & 1 \\ -1 & 0
    \end{pmatrix},\qquad 
    \mathcal B_{\tau',\tau} = \ii\sqrt{\alpha_{\tau'}}\sqrt{\alpha_{\tau}}\begin{pmatrix}
        \delta_{i_{\tau'},i_\tau} & \delta_{i_{\tau'},j_\tau} \\ \delta_{j_{\tau'},i_\tau} & \delta_{j_{\tau'},j_\tau}
    \end{pmatrix} \;\; (1\leq\tau<\tau'\leq k)
\end{equation} 
we can write $\frac12 X_\tau^T\mathcal DX_\tau = \xi_{i_\tau}\xi_{j_\tau}$ and can easily see that $X_{\tau'}^T\mathcal B_{\tau',\tau}X_\tau$ gives the $\tau',\tau$ term of the sum on the right side of Eq. \eqref{eq:expanded_bond_terms}. Therefore we may write
\begin{equation}
    -\frac12\xi^T\Amat \xi = -\frac12 \sum_{\tau=1}^{k}X_\tau^T\mathcal DX_\tau -\sum_{\tau<\tau'}X_{\tau'}^T\mathcal B_{\tau',\tau}X_\tau
\end{equation}
By constructing the full vector $\xi = 
    \begin{bmatrix}
        X_{1} & \cdots & X_{k}
    \end{bmatrix}^T = 
    \begin{pmatrix}
        \xi_{i_1,1} & \xi_{j_1,1} & \cdots & \xi_{i_k,k} & \xi_{j_k,k}   
    \end{pmatrix}^T$,
it is easy to show that:
\begin{equation}
    \frac12\sum_{\tau=1}^k X_\tau^T\mathcal DX_\tau = \frac12\xi^T\begin{bmatrix}
        \mathcal D & O_2 & \cdots & O_2 \\
        O_2 & \mathcal D & \cdots & O_2 \\
        \vdots & \vdots & \ddots & \vdots \\
        O_2 & O_2 & \cdots & \mathcal D \\
    \end{bmatrix}\xi,\qquad \sum_{\tau<\tau'}X_{\tau'}^T\mathcal B_{\tau',\tau}X_\tau = \frac12\xi^T\begin{bmatrix}
        O_2 & -\mathcal B_{2,1}^T & \cdots & -\mathcal B_{k,1}^T \\
        \mathcal B_{2,1} & O_2 & \cdots & -\mathcal B_{k,2}^T \\
        \vdots & \vdots & \ddots & \vdots \\
        \mathcal B_{k,1} & \mathcal B_{k,2} & \cdots & O_2 \\
    \end{bmatrix}\xi,
\end{equation}
where $O_2$ is the $2\times 2$ zero matrix.
This implies that $\Amat $ satisfies
\begin{equation}
\begin{aligned}
    -\frac12\xi^T\Amat \xi &= -\frac12\xi^T\pnths{\begin{bmatrix}
        \mathcal D & O_2 & \cdots & O_2 \\
        O_2 & \mathcal D & \cdots & O_2 \\
        \vdots & \vdots & \ddots & \vdots \\
        O_2 & O_2 & \cdots & \mathcal D \\
    \end{bmatrix}+\begin{bmatrix}
        O_2 & -\mathcal B_{2,1}^T & \cdots & -\mathcal B_{k,1}^T \\
        \mathcal B_{2,1} & O_2 & \cdots & -\mathcal B_{k,2}^T \\
        \vdots & \vdots & \ddots & \vdots \\
        \mathcal B_{k,1} & \mathcal B_{k,2} & \cdots & O_2 \\
    \end{bmatrix}}\xi.
\end{aligned}
\end{equation}
Therefore,
\begin{equation}\label{eq:Amat_derived}
    \Amat = \begin{bmatrix}
        \mathcal D & -\mathcal B_{2,1}^T & \cdots & -\mathcal B_{k,1}^T \\
        \mathcal B_{2,1} & \mathcal D & \cdots & -\mathcal B_{k,2}^T \\
        \vdots & \vdots & \ddots & \vdots \\
        \mathcal B_{k,1} & \mathcal B_{k,2} & \cdots & \mathcal D \\
    \end{bmatrix}.
\end{equation}
\subsection{Proof of Connection to Matchgate Formula} \label{appendix:Connection Proof}
Let $S$ and $\Lambda$ be the matrices defined in Section \ref{sec:Matchgate}. First, we prove that $S$ and $\Lambda$ are invertible matrices. 

\textbf{Proof of invertibility of $S$:} To prove that $S= M\otimes I_{2n}$ is invertible, we simply show that its inverse is given by $S^{-1} = K\otimes I_{2n}$, where $K$ is the inverse of $M$ with $K_{ij} = \sign(i-j)$. We must first prove that $K$ is the correct inverse of $M$, which would automatically imply that $K\otimes I_{2n}$ is the inverse of $S$, and hence that $S$ is invertible. 

Since $MK$ is a well-defined matrix product, the mixed-product rule for Kronecker products applies, and gives $(M\otimes I_{2n})(K\otimes I_{2n}) = (MK)\otimes I_{2n}$. Now we consider the matrix product $MK$ component-wise. Recalling that $M_{ij} = \sign(i-j)(-1)^{i+j}$,
\begin{equation}
    (MK)_{ij} = \sum_{k=1}^m M_{ik}K_{kj} = \sum_{k=1}^{m} \sign(i-k)(-1)^{i+k}\sign(k-j).
\end{equation}
The diagonal elements $i=j$ satisfy
\begin{equation}
    (MK)_{ii} = \sum_{k=1}^{m} \sign(i-k)^2(-1)^{i+k+1},
\end{equation}
and since we are able to write $\sign(i-k)^2 = (1-\delta_{ik})$, the sum reduces to just 
\begin{equation}
    (MK)_{ii} = 1 + \sum_{k=1}^{m}(-1)^{i+k+1}.
\end{equation}
We have the following identity for alternating sums of $\pm 1$:
\begin{equation}\label{eq:alternating_sum}
    \sum_{k=a}^{b}(-1)^k = \frac12\brkts{(-1)^a+(-1)^b}.
\end{equation}
With $a=1$ (odd) and $b=m$ (even), the remaining sum vanishes, leaving $(MK)_{ii} = 1$.

Now consider $i\neq j$. Let $H = \max(i,j)$ and $L = \min(i,j)$, so $H\neq L$, then
\begin{equation}
    (MK)_{ij} = \sum_{k=1}^{m} \sign((H-k)(L-k))(-1)^{i+k+1}\! = (-1)^i\brkts{\sum_{k=1}^{L-1} (-1)^{k+1} + \sum_{k=L+1}^{H-1} (-1)^{k} + \sum_{k=H+1}^{m} (-1)^{k+1}},
\end{equation}
and so, with $m$ an even integer and Eq. \eqref{eq:alternating_sum},
\begin{equation}
    (MK)_{ij} = \frac{(-1)^{i+1}}2\set{
    \brkts{\Big.-1-(-1)^{L}}
    + \brkts{\Big.(-1)^{L}+(-1)^{H}} 
    + \brkts{\Big.1-(-1)^{H}}},
\end{equation}
and thus $(MK)_{ij} = 0$ for $i\neq j$. This proves that $K = M^{-1}$, and hence that $S$ is invertible with $S^{-1} = K\otimes I_{2n}$.
\\[0.25cm]
\textbf{Proof of invertibility of $\Lambda$}. The definition of $\Lambda$ implies that its inverse can be simply given by
\begin{equation}\label{eq:lambda_inverse}
    \Lambda^{-1} = -\ii\bigoplus_{\tau=1}^k\pnths{\frac{1}{\alpha_\tau}\mathcal D}.
\end{equation}
Depicting $\Lambda$ and $\Lambda^{-1}$ as block matrices, and with $O_{2}$ the $2\times 2$ zero matrix, we have
\begin{equation}
\begin{aligned}
    \Lambda\Lambda^{-1} &= \begin{bmatrix}
        (-\ii\alpha_1\mathcal D)(-\ii\frac{1}{\alpha_1}\mathcal D) & O_{2} & \cdots & O_{2}
        \\
        O_{2} & (-\ii\alpha_2\mathcal D)(-\ii\frac{1}{\alpha_2}\mathcal D) & \cdots & O_{2}
        \\
        \vdots & \vdots & \ddots & \vdots
        \\
        O_{2} & O_{2} & \cdots & (-\ii\alpha_k\mathcal D)(-\ii\frac{1}{\alpha_k}\mathcal D)
    \end{bmatrix},
    \\
    &= \begin{bmatrix}
        -\mathcal D^2 & O_{2} & \cdots & O_{2}
        \\
        O_{2} & -\mathcal D^2 & \cdots & O_{2}
        \\
        \vdots & \vdots & \ddots & \vdots
        \\
        O_{2} & O_{2} & \cdots & -\mathcal D^2
    \end{bmatrix},
    \\
    &= \begin{bmatrix}
        I_2 & O_{2} & \cdots & O_{2}
        \\
        O_{2} & I_2 & \cdots & O_{2}
        \\
        \vdots & \vdots & \ddots & \vdots
        \\
        O_{2} & O_{2} & \cdots & I_2
    \end{bmatrix} = I_{2k}.
\end{aligned}
\end{equation}
Thus $\Lambda$ is invertible with $\Lambda^{-1}$ given by \eqref{eq:lambda_inverse}.

Now we are ready to prove our main claim:
\begin{equation}
    \Pf(S)\Pf(P^T\Lambda P + S)= \Pf(\Amat ),
\end{equation}
where $P$ is defined in Section \ref{sec:Matchgate}, and $\Amat$ is the matrix given in Eq. \eqref{eq:Amat_derived}. To begin, we write Eq. \eqref{eq:Pfaffian_inversion} with $A = S$, $B = \Lambda^{-1}$, and $C = P^T$:
\begin{equation}
    \Pf(S)\Pf(\Lambda^{-1} + PS^{-1}P^T) = \Pf(\Lambda^{-1})\Pf(P^T\Lambda P + S)
\end{equation}
This is justified as $S$ and $\Lambda$ are both invertible matrices, as we just proved. Move $\Pf(\Lambda^{-1})$ to the other side, using $\Pf(\Lambda^{-1}) = (-1)^k/\Pf(\Lambda)$ (Eq. \eqref{eq:inverse_Pfaffian}), and also move $\Pf(S)$ to the other side, using $\Pf(S) = \pm 1$ (shown in Section \ref{sec:Matchgate}) to write 
\begin{equation}
    \Pf(S)\Pf(P^T\Lambda P + S) = (-1)^k\Pf(\Lambda)\Pf(\Lambda^{-1} + PS^{-1}P^T)
\end{equation}
Now define $B = e^{-\ii\pi/4}\bigoplus_{\tau=1}^k (\sqrt{\alpha_\tau}I_2)$, so
\begin{equation}
    \det B = \prod_{\tau=1}^k (-\ii\alpha_\tau) = \prod_{\tau=1}^k \Pf(-\ii\alpha_\tau\mathcal D) = \Pf(\Lambda),
\end{equation}
where we make use of the direct sum Pfaffian identity (Eq. \eqref{eq:direct_sum_Pfaffian}). We use $B$ to perform a congruence transformation (Eq. \eqref{eq:congruence-transform}):
\begin{equation}
    \Pf(S)\Pf(P^T\Lambda P + S) = (-1)^k\det(B)\Pf(\Lambda^{-1} + PS^{-1}P^T) = (-1)^k\Pf(B^T(\Lambda^{-1} + PS^{-1}P^T)B)
\end{equation}
We now show that $B^T(\Lambda^{-1} + PS^{-1}P^T)B = -\Amat $, block-by-block. We first compute $B^T\Lambda^{-1}B$, noting that $B^T = B$:
\begin{equation}
\begin{aligned}
    B^T\Lambda^{-1}B &= \begin{bmatrix}
        (e^{-\ii\pi/4}\sqrt{\alpha_1}I_2)(\frac{1}{\ii\alpha_1}\mathcal D)(e^{-\ii\pi/4}\sqrt{\alpha_1}I_2) & \cdots & O_{2}
        \\
        \vdots & \ddots & \vdots
        \\
        O_{2} & \cdots & (e^{-\ii\pi/4}\sqrt{\alpha_k}I_2)(\frac{1}{\ii\alpha_k}\mathcal D)(e^{-\ii\pi/4}\sqrt{\alpha_k}I_2)
    \end{bmatrix} 
    \\
    &= \begin{bmatrix}
        -\mathcal D & O_{2} & \cdots & O_{2}
        \\
        O_{2} & -\mathcal D & \cdots & O_{2}
        \\
        \vdots & \vdots & \ddots & \vdots
        \\
        O_{2} & O_{2} & \cdots & -\mathcal D
    \end{bmatrix}
\end{aligned}
\end{equation}
Next we calculate $B^TPS^{-1}P^TB$. It will be easiest to first calculate $PS^{-1}P^T$, with the unified notation $i_\tau = \ell_{\tau,1}$ and $j_\tau = \ell_{\tau,2}$:
\begin{equation}
    (PS^{-1}P^T)_{(\tau,a),(\tau',b)} = (S^{-1})_{(\tau,\ell_{\tau,a}),(\tau',\ell_{\tau',b})} = K_{\tau,\tau'}\delta_{\ell_{\tau,a},\ell_{\tau',b}} = \sign(\tau-\tau')\delta_{\ell_{\tau,a},\ell_{\tau',b}}.
\end{equation}
Finally,
\begin{equation}
\begin{aligned}
    (B^TPS^{-1}P^TB)_{(\tau,a),(\tau',b)} &= \sum_{(t,s)}\sum_{(t',s')}(B^T)_{(\tau,a),(t,s)}\times(PS^{-1}P^T)_{(t,s),(t's')}\times(B)_{(t's'),(\tau',b)},
    \\
    &= -\ii\sqrt{\alpha_\tau}\sqrt{\alpha_{\tau'}}\sum_{(t,s)}\sum_{(t',s')}\delta_{a,s}\delta_{\tau,t}\times\sign(t-t')\delta_{\ell_{t,s},\ell_{t',s'}}\times \delta_{b,s'}\delta_{\tau',t'},
    \\
    &= -\ii\sqrt{\alpha_\tau}\sqrt{\alpha_{\tau'}}\sign(\tau-\tau')\delta_{\ell_{\tau,a},\ell_{\tau',b}}.
\end{aligned}
\end{equation}
Returning to $i,j$ notation, this implies that in block-row $\tau$ and block-column $\tau'$,
\begin{equation}
    (B^TPS^{-1}P^TB)_{(\tau),(\tau')} = -\ii\sqrt{\alpha_\tau}\sqrt{\alpha_{\tau'}}\begin{pmatrix}
    \delta_{i_{\tau},i_{\tau'}} & \delta_{i_{\tau},j_{\tau'}} \\
    \delta_{j_{\tau},i_{\tau'}} & \delta_{j_{\tau},j_{\tau'}}    
    \end{pmatrix}\sign(\tau-\tau') = \begin{cases}
        -\mathcal B_{\tau,\tau'} & \tau > \tau', \\
        O_2 & \tau = \tau', \\
        \mathcal B_{\tau',\tau}^T & \tau < \tau'.
    \end{cases}
\end{equation}
Putting together our two pieces, we have
\begin{equation}
    B^T(\Lambda^{-1} + PS^{-1}P^T)B = \begin{bmatrix}
        -\mathcal D & O_{2} & \cdots & O_{2}
        \\
        O_{2} & -\mathcal D & \cdots & O_{2}
        \\
        \vdots & \vdots & \ddots & \vdots
        \\
        O_{2} & O_{2} & \cdots & -\mathcal D
    \end{bmatrix} + \begin{bmatrix}
        O_{2} & \mathcal B_{2,1}^T & \cdots & \mathcal B_{k,1}^T
        \\
        -\mathcal B_{2,1} & O_{2} & \cdots & \mathcal B_{k,2}^T
        \\
        \vdots & \vdots & \ddots & \vdots
        \\
        -\mathcal B_{k,1} & -\mathcal B_{k,2} & \cdots & O_{2}
    \end{bmatrix} = -\Amat ,
\end{equation}
and we are able to conclude that $\Pf(S)\Pf(P^T\Lambda P + S) = (-1)^k\Pf(-\Amat ) = \Pf(\Amat )$, completing our proof that the matchgate Pfaffian formula Eq. \eqref{eq:theformula(matchgate)} gives the exact same result as our formula Eq. \eqref{eq:theformula}.

\subsection{Bipartite Configurations and Real Pfaffians}\label{Appendix:Bipartite Proof}

\begin{figure}[t]
    \centering

\begin{tikzpicture}

\begin{scope}
  \foreach \s/\x in {1/0, 2/1.5, 3/3.0} {
    \node[colA] (t\s) at (\x, 1.9) {$\s$};
    \node[colB] (b\s) at (\x, 0.0) {$\s$};
  }
  \node[font=\small, anchor=east] at (-0.45, 1.9) {$\varsigma=1$};
  \node[font=\small, anchor=east] at (-0.45, 0.0) {$\varsigma=2$};
  \foreach \s in {1,2,3} \draw[onsite] (t\s) -- (b\s);
  \foreach \i/\j in {1/2, 2/3, 3/1} {
    \draw[bond] (t\i) -- (b\j);
    \draw[bond] (t\j) -- (b\i);
  }
  \draw[onsite] (-0.45,-0.85) -- (0.05,-0.85) node[right, font=\scriptsize] {on-site ($\mu$)};
  \draw[bond]   (1.75,-0.85) -- (2.25,-0.85) node[right, font=\scriptsize] {neighbour ($V$)};
  \node[tag] at (-1.45, 2.85) {(a)};
\end{scope}

\begin{scope}[xshift=7.0cm, yshift=0.95cm]
  \foreach \k in {1,...,5} {
    \pgfmathsetmacro{\ang}{90-60*(\k-1)}
    \ifodd\k \node[colA] (h\k) at (\ang:1.45) {$\k$};
    \else    \node[colB] (h\k) at (\ang:1.45) {$\k$}; \fi
  }
  \foreach \k in {6} {
    \pgfmathsetmacro{\ang}{90-60*(5)}
    \ifodd\k \node[colA] (h6) at (\ang:1.45) {$\k$};
    \else    \node[colA] (h\k) at (\ang:1.45) {$\k$}; \fi
  }
  \draw[bond] (h1) -- node[slot]{1} (h2);
  \draw[bond] (h2) -- node[slot]{4} (h3);
  \draw[bond] (h3) -- node[slot]{2} (h4);
  \draw[bond] (h4) to[bend left=34]  node[slot]{3} (h5);
  \draw[bond] (h4) to[bend right=34] node[slot]{5} (h5);
  \node[tag] at (-1.95, 1.90) {(b)};
  \draw[bond] (h1) -- node[slot]{6} (h4);
\end{scope}

\begin{scope}[xshift=12.0cm, yshift=0.95cm]
  \foreach \k in {1,...,3} {
    \pgfmathsetmacro{\ang}{90-120*(\k-1)}
    \ifodd\k \node[colC] (g\k) at (\ang:1.45) {$\k$};
    \else    \node[colC] (g\k) at (\ang:1.45) {$\k$}; \fi
  }
  \draw[oddc] (g1) -- node[slot, text=black]{1} (g2);
  \draw[oddc] (g2) -- node[slot, text=black]{2} (g3);
  \draw[oddc] (g3) -- node[slot, text=black]{3} (g1);
  \node[tag] at (-1.45, 1.85) {(c)};
\end{scope}

\end{tikzpicture}

    \caption{Examples of colorings of various bond graphs. (a) Two-coloring of the $t$-$V$-$\mu$ model on a three-site ring, with all possible edges included. Labels with $\varsigma = 1$ are colored black, and labels with $\varsigma = 2$ are colored white. Dashed edges correspond to the operators $\gamma_{s,1}\gamma_{s,2}$ on the same site $s\in\set{1,2,3}$, while solid edges correspond to the operators $\gamma_{i_\tau,1}\gamma_{j_\tau,2}$ and $\gamma_{i_\tau,2}\gamma_{j_\tau,1}$ between different sites. Note that no edges are drawn between labels of the same color, so all bond graphs for this model are bipartite, despite the three-site ring not being bipartite. (b) Two-coloring of a hexagonally-arranged six-label bond diagram, where the number on an edge denotes the $\tau$ that edge is drawn. Labels 4 and 5 share two edges, and since label 6 shares no edges its color may be set arbitrarily. (c) An example of the bond diagram of a three-cycle, which is not bipartite. Any two-coloring of the labels $\ell = 1, 2, 3$ will result in one of the edges $\tau=1,2,3$ connecting two labels of the same color.}
    \label{fig:bond_graphs}
\end{figure}
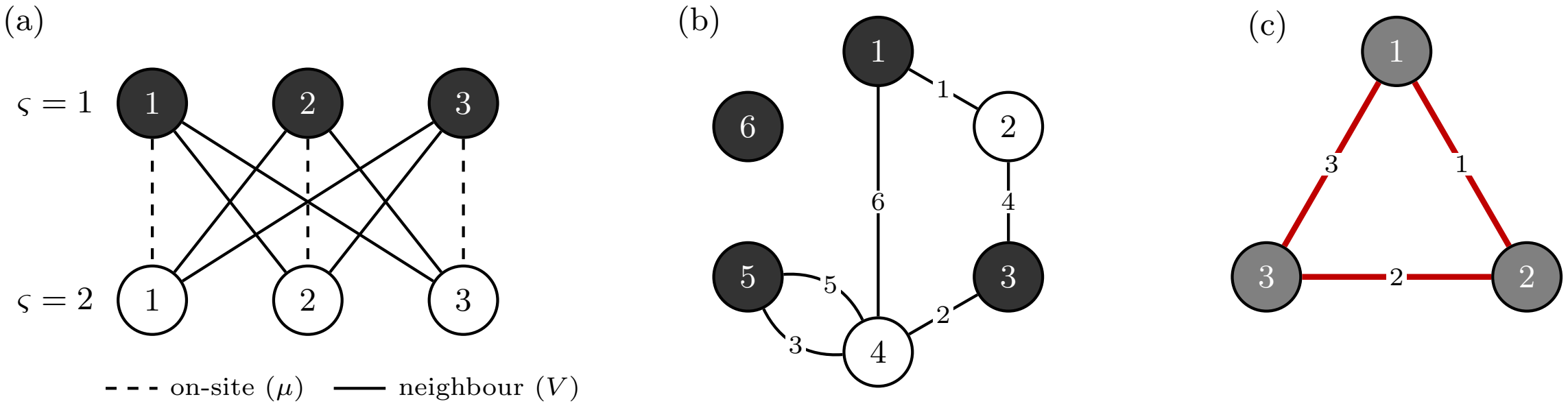

We define the \textit{bond graph} of the configuration to be a multigraph with one vertex for each label $\ell$ and $k$ edges $e_\tau = \set{i_\tau,j_\tau}$ connecting labels $i_\tau$ and $j_\tau$. The bond graph being a multigraph simply means parallel (repeat) bonds are allowed, so $\tau\neq\tau'$ does not imply $e_\tau\neq e_{\tau'}$. A bond graph is defined to be \textit{bipartite} if there exists a \textit{two-coloring}, i.e. a function $c:\set{\ell}\to\set{+1,-1}$ with the property $c(i_\tau) + c(j_\tau) = 0$ for all $\tau$. A simple example of a non-bipartite bond graph is that of the three-cycle in Fig. \ref{fig:bond_graphs}:
\begin{equation}
    \qquad\left.\begin{aligned}
        c(1) + c(2) &= 0
        \\
        c(2) + c(3) &= 0
        \\
        c(3) + c(1) &= 0\;\;
    \end{aligned}\right\} \;\; \begin{aligned}
        &\text{cannot simultaneously be true}
    \end{aligned}
\end{equation}
\\
Note that a sufficient condition for a bond graph to be bipartite is to ensure $\set{i_\tau}_{\tau=1}^k\cap\set{j_{\tau}}_{\tau=1}^k = \varnothing$, in which case we can define the coloring $c$ by its images: $c(\set{i_\tau}_{\tau=1}^k) = 1$ and $c(\set{j_\tau}_{\tau=1}^k) = -1$.

We claim that if the bond graph of a configuration is bipartite with real coefficients $\alpha_\tau$, then there exists a matrix $\mathcal J$ giving the congruence transformation $\mathcal J^T\Amat\mathcal J = \Amat_R$, where $\Amat_R$ is a real matrix with $\Pf(\Amat) = \det(\mathcal J)\Pf(\Amat_R) = \pm\Pf(\Amat_R)$. 

\textit{Remark}: The requirement that $\alpha_\tau$ be real is not absolute; however, without this, the matrix $\mathcal J$ may only exist for very rare or highly fine-tuned configurations. Even worse, if $\alpha_\tau$ is complex, then $\Pf(\Amat)$ itself is generally complex and carries a phase --- even for bipartite bond graphs --- so a QMC phase problem is unavoidable. Even in the few cases where it is possible to construct $\mathcal J$, the computational gains from calculating $\Pf(\Amat_R)$ instead of $\Pf(\Amat)$ would still be minimal in the face of a phase problem. We recommend just evaluating $\Pf(\Amat)$ directly if any $\alpha_\tau\notin\mathbb R$.

Suppose $c$ is a two-coloring of a bipartite bond graph, and let $\mathcal J$ be a diagonal matrix with the entry along the diagonal corresponding to label $\ell_{\tau,a}$ given by
\begin{equation}
    \mathcal J_{(\tau,a)} = \frac{e^{-\ii\pi c(\ell_{\tau,a})/4}}{\sqrt{\sign(\alpha_\tau)}}.
\end{equation}
(We are assuming $\alpha_\tau\neq 0$.) Since $c(\ell_{\tau,1}) + c(\ell_{\tau,2}) = 0$ for a two-coloring $c$, we immediately have
\begin{equation}
    \mathcal J_{(\tau,1)}\mathcal J_{(\tau,2)} = \sign(\alpha_\tau) \quad\implies\quad \det(\mathcal J) = \prod_{\tau=1}^k\sign(\alpha_\tau).
\end{equation}
Computing $\Amat_R = \mathcal J^T\Amat\mathcal J$, we find that on the block diagonal:
\begin{align*}
    (\Amat_R)_{(\tau,a),(\tau,b)} = e^{-\ii\pi (c(\ell_{\tau,a})+c(\ell_{\tau,b}))/4}\sign(\alpha_\tau)
    \Amat_{(\tau,a),(\tau,b)}.
\end{align*}
Since $\Amat_{(\tau,1),(\tau,1)}=\Amat_{(\tau,2),(\tau,2)} = 0$, we find that since $\Amat$ has blocks $\mathcal D$ along its diagonal, then $\Amat_R$ instead has blocks $\mathcal D_\tau = \sign(\alpha_\tau)\mathcal D$ along its diagonal. 

Off the block-diagonal, with block-row $\tau'$ and block column $\tau$, we instead have (for $\tau<\tau'$)
\begin{align*}
    (\Amat_R)_{(\tau',a),(\tau,b)} = \ii e^{-\ii\pi (c(\ell_{\tau',a})+c(\ell_{\tau,b}))/4}\sqrt{\abs{\alpha_{\tau'}\alpha_\tau}}
    \delta_{\ell_{\tau',a},\ell_{\tau,b}}.
\end{align*}
Since the $\delta$ forces $\ell_{\tau',a} = \ell_{\tau,b}$ for nonzero entries, this becomes
\begin{equation}
    (\Amat_R)_{(\tau',a),(\tau,b)} = \ii(-\ii)^{c(\ell_{\tau',a})}\sqrt{\abs{\alpha_{\tau'}\alpha_\tau}}
    \delta_{\ell_{\tau',a},\ell_{\tau,b}} = c(\ell_{\tau',a})\sqrt{\abs{\alpha_{\tau'}\alpha_\tau}}
    \delta_{\ell_{\tau',a},\ell_{\tau,b}},
\end{equation}
since $(-\ii)^{c(\ell_{\tau,a})} = -\ii c(\ell_{\tau,a})$. These off-diagonal blocks, when written in $i,j$ notation, are given in Eq. \eqref{eq:real_B_offdiagonal}. 

Therefore $\mathcal J^T\Amat\mathcal J = \Amat_R$ is a real matrix, and we use the congruence transformation Eq. \eqref{eq:congruence-transform} along with $\det(\mathcal J) = \pm 1$ to conclude that when the bond graph of a configuration is bipartite, the Pfaffian weight in Eq. \eqref{eq:theformula} is indeed real, and may be given by
\begin{equation}
    \frac1{\Tr(\idop)}\Tr\pnths{\prod_{\tau=1}^k(\idop - \ii\alpha_\tau\gamma_{i_\tau}\gamma_{j_\tau})} = \det\mathcal J\Pf(\Amat_R) = \pnths{\prod_{\tau=1}^k{\sign(\alpha_\tau)}}\Pf(\Amat_R).
\end{equation}

\subsection{The Zigzag Majorana-Hubbard Model as a Kitaev Magnet}\label{kitaevmagnet}
Here we give details of the relationship between the Zigzag Majorana-Hubbard model and a Kitaev magnet using the parton decomposition. We begin by recalling the Kitaev Honeycomb model, which is a bond-dependent spin model, given by
\begin{equation}
H_{\mathrm{Kitaev}}= -J \sum_{\langle ij\rangle_a} \sigma^a_i \sigma^a_j.
\end{equation}
Each bond $\langle ij\rangle_a$ is associated with an index $a=1,2,$ or $3,$ and the interaction then is through the corresponding Pauli matrix. We then introduce four Majorana operators per site, 
$i,$ which we call $b_i^x,b_i^y,b_i^z,$ and $c_i$, and we make the identification
\begin{equation}
\sigma^a_i = \ii\, b^a_i c_i , \qquad D_i \equiv b^x_i b^y_i b^z_i c_i = 1.
\end{equation}
Using the anticommutation relations of Majorana fermions, as well as the constraint $D_i$, one can show that the spin operators $\sigma_i^a$ obey the commutation and anticommutation relations of Pauli matrices.

With this identification, we see that we can write the Kitaev Honeycomb model terms as
\begin{equation}
\sigma^a_i \sigma^a_j = (\ii b^a_i c_i)(\ii b^a_j c_j) = b^a_i b^a_j\, c_i c_j = -\ii\, \hat u_{ij}\, c_i c_j , \qquad \mathrm{where} \quad \hat u_{ij} \equiv \ii b^a_i b^a_j.
\end{equation}
The bond operators $\hat{u}_{ij}$ all commute with each other since every $b_i^a$ is in only one of these operators. They are thus conserved in the Kitaev Honeycomb model and have eigenvalues $\pm 1$. Thus there is a mapping from the Kitaev Honeycomb model to a quadratic Majorana model:
\begin{equation}
H = i J \sum_{\langle ij\rangle} \hat u_{ij}\, c_i c_j,
\end{equation}
where $\hat u_{ij}= \pm 1$ is a gauge choice. This gauge choice shows up in two ways in the spin model, through two conserved quantities. The first conserved quantity is the flux through hexagon $p$,
\begin{equation}
W_p = \prod_{i\in p} \sigma_i^{a(i)},
\end{equation}
which is $+1$ everywhere if we choose $u_{ij}=1$ everywhere except for when we cross the boundary. The APBC then make their presence known in the spin model through the conserved quantity
\begin{equation}
W_{\mathrm {loop}} = \prod_{i\in \mathrm{chain}
}\sigma^c_i = -\prod_{\mathrm{bonds\;in\; loop}} \hat{u}_{ij},\end{equation}
where the chain is a zigzag chain which winds around the Honeycomb lattice torus. It is built from two bond types and $c$ is the third bond type unrepresented in the chain. When translated into the Majorana gauge link model, we see that the Majorana fermion with APBC in one direction corresponds to one of the three possible loop quantities being negative, and the other two positive. There are only two independent loop eigenvalues, so fixing $\hat{u}_{ij}=\pm 1$ for every bond puts us in a specific set of $W_p, W_{\mathrm{loop}}$ sectors in the spin model's Hilbert space.

Finally, it turns out that the full four-fermi Majorana model corresponds to a Kitaev magnet with higher order spin terms, which we can see from
\begin{equation}
g\, s_{a_0,b_1} s_{a_2, b_3}\, \gamma_{a_0}\gamma_{b_1}\gamma_{a_2}\gamma_{b_3} =  -g\, \sigma^a_{a_0}\sigma^a_{b_1}\sigma^a_{a_2}\sigma^a_{b_3},
\end{equation}
where $s_{ij}$ are positive one except for when crossing the boundary. The spin interaction is importantly the same Pauli component on all four sites, yielding a full Kitaev magnet Hamiltonian of
\begin{equation}
H = -t \sum_{\langle ij\rangle_a} \sigma^a_i \sigma^a_j \;-\; g \sum_{\mathbf{R},\text{\Parallelogramm}} \sigma^a_{a_0}\sigma^a_{b_1}\sigma^a_{a_2}\sigma^a_{b_3}.
\end{equation}

One final thing we will consider in this section is the Haldane term in the Kitaev magnet language, since the Haldane mass is the term that we see enhanced in our simulations as we increase $g$. One can show that for two sites on the same sublattice $p,q$, and their common neighbor $n$, we have
\begin{equation}
(\sigma^a_p \sigma^a_n)(\sigma^b_q \sigma^b_n)  = \hat u_{pn}\hat u_{qn}\; c_p c_q  = i\,\epsilon_{abc}\;\sigma^a_p\,\sigma^c_n\,\sigma^b_q,
\end{equation}
and so
\begin{equation}
i\, s_{pn} s_{qn}\, \gamma_p \gamma_q \;=\; -\,\epsilon_{abc}\;\sigma^a_p\,\sigma^c_n\,\sigma^b_q .
\end{equation}
Second nearest neighbor terms are thus three-spin products, and the Haldane operator is $m(\mathbf{R}) = d_A(\mathbf{R})-d_B(\mathbf{R})$, where
\begin{equation}
d_A(R) = -\sum_{n \in B} \sigma^a_p \sigma^c_n \sigma^b_q , \qquad
d_B(R) = +\sum_{n \in A} \sigma^a_p \sigma^c_n \sigma^b_q .
\end{equation}
This is precisely what Kitaev obtains at third order in a magnetic field \cite{Kitaev_2006}. Such a field term can also be expressed in the Majorana language as
\begin{equation}
\sigma^x_j \sigma^y_k \sigma^z_l = -i\,(\sigma^x_j\sigma^x_n)(\sigma^y_k\sigma^y_n)(\sigma^z_l\sigma^z_n) = \pm\, \hat u_{jn}\hat u_{kn}\hat u_{ln}\; c_j c_k c_l c_n,
\end{equation}
which is the ``Y'' site and three neighbors Majorana Honeycomb model explored by C. Li and Franz in 2018 \cite{LiFranz2018}. Their model is odd under time-reversal, whereas the model we introduce here is even under time reversal.

\subsection{Checks of the Quantum Monte Carlo Against Exact Diagonalization}

Here we include small lattice data ($L=3$) where we check observables for the Zigzag Majorana-Hubbard model against exact diagonalization. Table I shows the vast majority of the data within $2\sigma$ of the ED results, with results both above and below the exact answers.

\begin{table}[ht]\centering\footnotesize
\caption{Comparison between ED and QMC for $L=3$. Three observables are compared, structure factors $S_K$, and $S_H,$ and Haldane correlation ratio $R_H$.}
\label{tab:tails}
\begin{tabular}{@{}lllrclrclrc@{}} \toprule
$\beta t$ & $g/t$
 & \multicolumn{3}{c}{$S_K$}  & \multicolumn{3}{c}{$S_H$} & \multicolumn{3}{c}{$R_H$} \\
 & & QMC & ED & $\sigma$ &  QMC & ED & $\sigma$ & QMC & ED & $\sigma$ \\
\midrule
2.0 & 0.16 & 2.196(29) & 2.1811 & $+0.5$ &  6.680(63) & 6.7023 & $-0.4$ & 0.4439(78) & 0.4386 & $+0.7$ \\
2.0 & 0.225 & 2.030(84) & 2.0563 & $-0.3$ &  6.60(26) & 6.9103 & $-1.2$ & 0.418(30) & 0.4443 & $-0.9$ \\
4.2 & 0.075 & 2.375(17) & 2.4044 & $-1.7$ & 6.403(25) & 6.4039 & $-0.0$ & 0.4198(51) & 0.4294 & $-1.9$ \\
4.2 & 0.16 & 2.184(35) & 2.1891 & $-0.1$ &  6.836(84) & 6.7376 & $+1.2$ & 0.4464(94) & 0.4406 & $+0.6$ \\
6.3 & 0.125 & 2.272(18) & 2.2706 & $+0.1$ &  6.591(40) & 6.6141 & $-0.6$ & 0.4316(44) & 0.4369 & $-1.2$ \\
6.3 & 0.16 & 2.148(18) & 2.1891 & $-2.3$ &  6.588(71) & 6.7376 & $-2.1$ & 0.4272(95) & 0.4406 & $-1.4$ \\
8.4 & 0.16 & 2.164(30) & 2.1891 & $-0.8$ &  6.827(52) & 6.7376 & $+1.7$ & 0.4436(85) & 0.4406 & $+0.4$ \\
\bottomrule
\end{tabular}

\end{table}

\subsection{Determining the Temperature to Use for Each System Size}

For relativistic fermions, the $\beta t$ value that yields zero-temperature physics scales linearly with system dimension, $\beta t = a_\beta L$. This $a_\beta$ coefficient must be determined empirically. Here we show data from several simulations justifying our choice of $a_\beta = 0.7$.

\begin{figure}\centering
\includegraphics[width=0.94\textwidth]{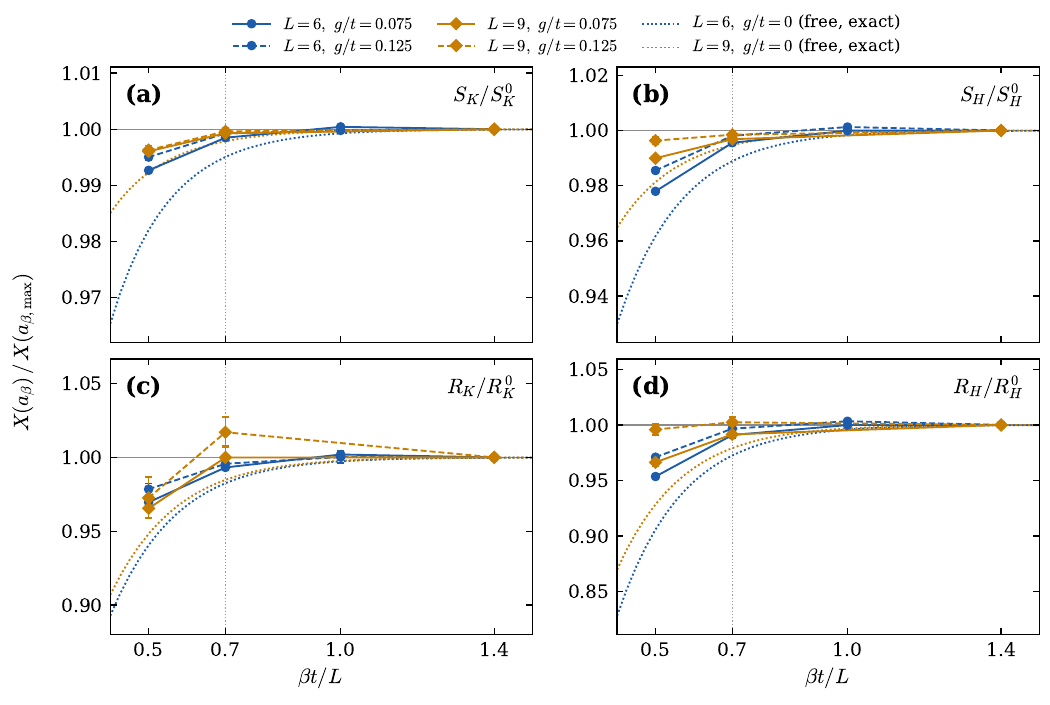}
\caption{Data points: the QMC observable values at different temperatures and system sizes, each divided by its value at $a_{\beta,\mathrm{max}}=1.4$. Dotted curves: free fermions divided by their $T=0$ value. The larger the coupling, the earlier the plateau hits where the data is cold enough. For the interacting QMC data in the production runs, we use $a_\beta = 0.7$, which is indicated by the vertical line. For the free data we set $T=0$.}
\label{fig:rationorm}
\end{figure}

\end{document}